\documentclass[12pt]{article}
\pdfoutput=1
\usepackage{float}
\usepackage[final]{graphicx}
\usepackage{amssymb,amsmath}
\numberwithin{equation}{section}
\usepackage{commath}
\usepackage{epsfig}
\usepackage{epstopdf}
\usepackage{latexsym}
\usepackage{graphicx}
\usepackage{subfigure}
\usepackage{booktabs}
\usepackage{hyperref}
\usepackage{tkz-euclide}

\usepackage{makeidx}
\usepackage{cite}
\usepackage{bm}
\usepackage{geometry}
\usepackage{braket}
\usepackage[margin=20pt,small]{caption}

\usepackage[toc]{appendix}

\usepackage{tikz}
\usetikzlibrary{calc,decorations.markings,arrows.meta,shapes.misc,decorations.pathmorphing,calc,bending}

\usetikzlibrary{arrows.meta,shapes.misc,decorations.pathmorphing,calc,bending}

\tikzset{
  branch point/.style={cross out,draw=black,fill=none,minimum size=2*(#1-\pgflinewidth),inner sep=0pt,outer sep=0pt}, 
  branch point/.default=5
}
\tikzset{
  branch cut/.style={
    decorate,decoration=snake,
    to path={
      (\tikztostart) -- (\tikztotarget) \tikztonodes
    },
    }
  }

\usepackage{color}
\usepackage{datetime}
  
\ifpdf
\fi

\definecolor{cardinal}{rgb}{0.6,0,0}
\definecolor{darkgreen}{rgb}{0,0.5,0}
\definecolor{golden}{rgb}{0.92, 0.7, 0}
\definecolor{midnight}{rgb}{0, 0, 0.5}
\definecolor{darkblue}{rgb}{0.2, 0, 0.8}

\newcommand{\be}{\begin{equation}}
\newcommand{\ee}{\end{equation}}
\newcommand{\bea}{\begin{eqnarray}}
\newcommand{\eea}{\end{eqnarray}}

\begin{document}

\begin{titlepage}

\bigskip
\bigskip
\bigskip
\centerline{{\bf Modular quantization, Floquet CFT and gravity in (A)dS}}

\bigskip
\begin{center}
\ Suchetan Das\footnote{\texttt{suchetan1993@gmail.com }},  

\end{center}

\renewcommand{\thefootnote}{\arabic{footnote}}

\begin{center}
{School of Physical Sciences, Indian Association for the Cultivation of Science,\\
2A and 2B Raja S. C. Mullick Road, Jadavpur Kolkata-700032, India.}


\end{center}
\bigskip
\bigskip
\vspace{-0.20in}
\begin{abstract}

\noindent 
Modular quantization of certain 2d CFT, as extensively studied in \cite{Das:2026npy}, is expected to be useful framework to capture nonperturbative gravitational effects of a subregion bounded by horizon, while simultaneously reproduce thermodynamics as well as semiclassical EFT in a suitable limit. Here, we argue that the previous observation on unitarity restoration after Page time is explicitly related to change in vacuum dominance in `closed string' channel. Correspondingly, in the `open string' or stretched horizon picture, this is related to change in boundary condition at stretched horizon after Page time, where a Dirichlet stretched horizon materializes to a boundary with non-zero absorption and reflection, which we dub as `EXotic stretched horizon'. Collectively, our results suggest that, while gravitational backreaction corresponding to heavy massive bulk scalar can be understood from the change in normal mode spectrum in Dirichlet stretched horizon background, the breakdown of EFT is encoded through edge modes or change in stretched horizon boundary condition. We connect such appearance of non-zero edge modes as well as post-Page breakdown of EFT with a dynamical phase transition in Floquet CFT framework. We also comment on explicit de-Sitter(dS) construction if we connect the origin of modular time with Floquet stroboscopic time. In this set-up, the non-trivial interior with dS core and it's dynamics for a single sided BTZ black hole, is expected to be captured from exterior stretched horizon and the change in encoded boundary condition. We also discuss the possibility of constructing a large gapped holographic CFT from a free bosonic BCFT by exploiting channel duality in modular quantization.
\end{abstract}

\newpage


\end{titlepage}
\tableofcontents


\rule{\textwidth}{.5pt}\\

\section{Introduction}\label{intro}

AdS/CFT correspondence\cite{Maldacena:1997re},\cite{Aharony:1999ti} as the best understood framework for holography, has sharpened our understanding on how bulk gravity as well as bulk EFT(with perturbative correction) are redundantly encoded in certain non-gravitational boundary UV theory like holographic CFT through it's distinct properties of Hilbert space\cite{Heemskerk:2009pn}-\cite{Kaplan:AdSCFT}. In particular, the remarkable point of AAdS$_{3}$(asymptotically AdS$_{3}$)/CFT$_{2}$ correspondence is that it has been checked for innumerous tests for which the exact CFT description is not needed. The key factor is the boundary Virasoro algebra, which is independently realized by Brown and Henneaux \cite{Brown:1986nw} through the algebra of charges associated to large diffeomorphism at the boundary of AAdS$_{3}$. Hence, by using some minimal inputs like large $c$ (with $c=\frac{3l_{AdS}}{2G_{N}}$ ) 2d CFT with a large gap and a large $c$ factorization as a generalized free field(GFF) limit, one can study many holographic features of emergent AAdS$_{3}$ spacetime without assuming any independent top-down realization. In spite of it's success, some bulk features like the emergence of horizon as well as capturing near horizon physics is found to be difficult to probe directly through boundary CFT Hilbert space. The key reason behind this difficulty might be the CFT Hilbert space, which is usually constructed in radial quantization, does not contain an intrinsic notion of thermality like Euclidean time circle. The formal way to avoid this difficulty is to exploit conformal symmetry to study thermal properties by mapping the CFT to a thermal cylinder or on a torus. Even though, this is sufficient to study observables like thermal correlators or thermal partition function, the radially quantized CFT Hilbert space still lacks a formal notion of thermality as well as entanglement structure associated to subregion, which is supposed to be crucial to capture the holographic emergence of (near) horizon physics, having some universal features across any dimensions.

In this premise, quantizing a CFT with modular Hamiltonian, which was dubbed as `modular quantization' in \cite{Das:2024mlx}-\cite{Das:2026npy}, has been proved to be a useful framework. In particular, if we consider a CFT on a circle and let it evolve with (total) modular Hamiltonian for a subregion on the circle, there is an emergent notion of Euclidean time contours, which shrink to two emergent spatial fixed points of the modular flow. The remarkable point as first noted by Tada \cite{Tada:2019rls}\footnote{See also other related attempts in the similar context of angular quantization \cite{Agia:2022srj},\cite{Agia:2024wxx}, as well as for studying modular Hamiltonian with conformal boundary \cite{Ohmori:2014eia}, \cite{Cardy:2016fqc}}, by using conformal boundaries near the fixed points, one may able to define a new (modified) Virasoro algebra with an effective central charge $c_{eff}$ and hence a \textit{new} BCFT. The Hilbert space structure for the BCFT has been discussed in details in \cite{Das:2026npy}. Since the BCFT has an implicit notion of thermality through the Euclidean time circles, the microcanonical counting of the emergent Hilbert space explicitly defines a thermal entropy which also coincides with the entanglement entropy of the subregion by definition. However to explicitly compute it, in \cite{Das:2026npy}, we have used a version of `open-closed string' duality or a BCFT channel duality on thermal cylinder\footnote{See also similar attempt in \cite{Agia:2022srj}-\cite{Cardy:2016fqc}.}, which defines an independent `closed string' channel, which in the shrinking limit coincides with the subsector of Hilbert space in radial quantization made out of specific scalar primaries. We may think of this as \textit{CFT within a new BCFT}.

The major surprise of the channel duality is the notion of two emergent Hilbert spaces in the shrinking limit: the `edge Hilbert space" $\mathcal{H}_{edge}$ in the `open string' channel and the `interior' Hilbert space $\mathcal{H}_{int}$ in the `closed string' channel \cite{Das:2026npy}. If $H_{LR}=H_{L}-H_{R}$ is denoted as the total modular Hamiltonian, then in the shrinking limit we have the following construction \cite{Das:2026npy}:
\begin{align}
    &H_{L}|\psi\rangle^{edge}_{\lambda,h}=H_{R}|\psi\rangle^{edge}_{\lambda,h} = \lambda|\psi\rangle^{edge}_{\lambda,h}; \; H_{LR}|\psi\rangle^{edge}_{\lambda,h}=0; \; \text{where} \; |\psi\rangle^{edge}_{\lambda,h}\in \mathcal{H}_{edge} \nonumber \\
   &H_{LR}|\psi\rangle^{int}_{h} = 0; \; \text{where} \; |\psi\rangle^{int}_{h}\equiv \mathcal{O}_{h,h}(0,0)|0\rangle \; \text{and} \; |\psi\rangle^{int}_{h}\in \mathcal{H}_{int} 
\end{align}
We note that, $|\psi\rangle^{int}_{h}$ can only be realized as (zero) eigenstates of total or two-sided modular Hamiltonian. Here, $|0\rangle$ is the SL(2,$\mathbb{C}$) invariant conformal vacuum, which is defined through the shrinking limit of identity Ishibashi state in the `closed string' channel. Both, $|\psi\rangle^{edge}_{\lambda,h}$ and $|\psi\rangle^{int}_{h}$ are constructed out of same boundary primary scalar operator\footnote{In the `closed string' channel, this is usually referred to as the boundary condition changing(bcc) operators.} of conformal dimension $(h,h)$ located at the fixed point conformal boundary and acting on two different vacuum corresponding to two channels. By virtue of the duality, we proposed an isomorphism between these two emergent Hilbert spaces in \cite{Das:2026npy}. Also in \cite{Das:2026npy}, inspiring from Witten's background independent algebra of operator proposal \cite{Witten:2021unn},\cite{Witten:2023xze} \footnote{See also \cite{DeVuyst:2024khu},\cite{DeVuyst:2024fxc}.}, we argued that one should add these zero modes of $H_{LR}$ to the part of exterior algebra in the boundary limit, where the asymptotic observer corresponding to AdS-Rindler or BTZ spacetime lives and dressed in modular time. This is also potentially related to Unitarity resolution \cite{Maldacena:2001kr} for BTZ black hole as we noticed. However, without giving the clear dual AdS description of those states, the analysis remains incomplete.

In describing the dual of a CFT dressed in modular time, the standard route is to find the boundary-valued diffeomorphsim of the modular time frame and uplift it in the bulk AAdS$_{3}$ by using the general Banados metric \cite{Banados:1994tn} as a solution of vacuum Einstein equation. This general metric is also defined by the corresponding bulk diffeomorphism which preserves the Frafferman-Graham gauge. Apriori, such uplifting does not assume any pre-defined notion of holography. The only input required is the stress tensor for boundary valued diffeomorphism. In the context of modular time parametrizing diffeomorphism, such an uplifting will geometrize the conformal vacuum or the identity sector of `closed string' channel $|0\rangle$ to be a AdS-Rindler patch in the modular time ($t,\theta$) frame \cite{Das:2024mlx}, \cite{Das:2024vqe}. As we mentioned, the `closed string' channel vacuum is also the vacuum of two sided modular Hamiltonian, one can analytically continue to the two-sided AdS-Rindler patch. The metric after analytic continuation to Lorentzian time is the following, where $\theta:(-\infty,\infty)$:
\begin{align}\label{metric 1}
    ds^{2}_{|0\rangle} = -(r^{2}-r_{h}^{2})dt^{2}+\frac{dr^{2}}{r^{2}-r_{h}^{2}}+r^{2}d\theta^{2}
\end{align}
As noted in \cite{Das:2024mlx}, the uplifted bulk diffeomorphism corresponding to boundary valued large diffeomorphism, will map \textit{one} of the boundary fixed points into the bulk horizon at $r=r_{h}$. Hence, the natural description of modular quantization in `open string' channel should also be geometrized in the same background where the conformal boundary around fixed point should be mapped to some stretched horizon cut-off at $r=r_{h}+\epsilon$. In \cite{Das:2024mlx}, it is observed that the normal modes for massless scalar field in a Dirichlet stretched horizon background has \textit{exact} similar form of the Virasoro label corresponding to modified Virasoro algebra as well as label of primary operator mode expansion in modular quantization\cite{Das:2026npy}, provided one use the \textit{same} $\epsilon$ cut-off at stretched horizon and at the boundary. Iff one assume this, the microstates in the energy silver of BTZ black hole as originally constructed in \cite{Burman:2023kko}, has one to one correspondence with the CFT states made out of modified Virasoro descendants in modular quantization. By the virtue of channel duality and image sum\footnote{To compactify the boundary coordinate $\theta$ one could do this by taking the images of the other side$(L)$.}, one will also obtain the boundary limit of HHI correlator in BTZ black hole from the vacuum correlator in `closed string' channel as observed in \cite{Das:2026npy}. However, this is still an assumption to use \textit{same} cut-off scale $\epsilon$ for both bulk($r,t$) and boundary$(\theta,t)$ Hilbert space in two different location\footnote{In \cite{Das:2024vqe}, another justification was provided by identifying the similar structure of the so-called  classical `near horizon Virasoro algebra'\cite{Carlip:1999db}-\cite{Carlip:2002be} made out of charges associated with the horizon preserving large diffeomorphism. See also similar normal mode structure appearing beyond non-rotating BTZ as well as in higher dimensional black holes in a similar stretched horizon background \cite{Krishnan:2023jqn}-\cite{Das:2024fwg}.}.

To justify this assumption, one could take another path to geometrize the AAdS$_{3}$ representation of modular time frame as first discussed in \cite{Das:2022pez}. There, in stead of uplifting the boundary modular frame to the bulk, a direct geometrization of bulk observer corresponding to boundary modular Hamiltonian has been discussed. In particular, by using the F-G gauge preserving bulk extension of boundary Virasoro generators \cite{Anand:2017dav}, one can directly solve the bulk curve equations which parametrize the `bulk modular flow'. By solving this, one would end up with the following product metric AdS$^{BH}_{2}\times S^{1}$ upto a Weyl rescaling, with the following form:
\begin{align}\label{metric 2}
    ds^{2}= \frac{1}{\sin^{2}\phi}\left[d\phi^{2}-(\tilde{r}^{2}-r_{h}^{2})dt^{2}+\frac{d\tilde{r}^{2}}{\tilde{r}^{2}-r_{h}^{2}}\right]=\frac{1}{\sin^{2}\phi}\left[d\phi^{2}+ds^{2}_{\text{AdS}^{BH}_{2}}\right]; \; [\phi:(0,2\pi)]
\end{align}
Here AdS$^{BH}_{2}$ has the same coordinates ($\theta,t$) of the modular time frame with the only exception $\theta:(0,\infty)$. In other words, this metric can be viewed as bulk upliftment of boundary AdS$_{2}$ black hole. By definition, the bulk Virasoro representation reduces to the standard boundary Virasoro generators in the boundary limit and hence it should coincide with the same curve generated by modular frame. In \cite{Das:2024vqe}, it has been noticed that the fixed point corresponding to bulk observer as in this picture, is mapped to $\tilde{r}=r_{h}$ and hence reduces to the boundary fixed point in the boundary limit. Since these two descriptions (\ref{metric 1}) and (\ref{metric 2}) are complimentary and both preserve the same F-G gauge, the bulk fixed point description must coincide. Hence we could use the same cut-off. In other words, the uplifted fixed point cut-off at $\tilde{r}=r_{h}+\epsilon$ should coincide with the boundary cut-off of modular quantization as well as with the stretched horizon cut-off at $r=r_{h}+\epsilon$ in (\ref{metric 1}).

From the above discussions, one might wonder whether the \textit{natural} location for the CFT `open string' channel could be the bulk $(r,t)$ slice. Then there would be a possibility to construct the dual `closed string' channel located at asymptotic boundary with holographic CFT with $c=\frac{3l_{AdS}}{2G_{N}}$. However, as we mentioned, the boundary modular frame(on a circle) must have $\theta:(-\infty,\infty)$, as opposed to a AdS$_{2}$ black hole. In \cite{Das:2025cuq}, the boundary AdS$_{2}$ black hole has been understood from the modular frame of CFT on a strip. Also it is observed that by `gluing' same CFT on two strips into a cylinder, the thermal partition function becomes factorized and hence one in principle construct the modular time frame on a circle by this procedure. Even though, it sounds like a mechanical coincidence, this is well justified by the following two observations:
\begin{itemize}
    \item The Euclidean time circles on the complex plane has an effective decoupling limit at $\theta=0$, where the size of the circle becomes infinite or it approaches towards a straight line. One can also see from the figure (1) of \cite{Tada:2019rls}, the direction of the time circles are reverted for $\theta>0$ and $\theta<0$.
    \item In \cite{Das:2026npy}, we have constructed the highest weight representation of modular Virasoro algebra(MVA) by constructing a vacuum $|0\rangle_{\epsilon}$ on $\theta=0$ which maps the Euclidean time to be infinite and provides a natural path integral interpretation of vacuum state.
\end{itemize}
Thus, it is natural to construct the full modular curves of a CFT on a circle by gluing the same on two strips. Geometrically, this is also visualized by a Weyl transformation, which maps $ds^{2}_{AdS^{BH}_{2}}\rightarrow \Omega^{2}ds^{2}_{dS_{2}^{SP}}$ in conformal frame. Here $ds^{2}_{dS_{2}^{SP}}$ is the 2d static patch metric with $\theta:(-\infty,\infty)$. However, the real question being on how in the bulk $(r,t)$, one could obtain such procedure. As we will review in section (\ref{sec2.2}), geometrically this is possible by analytically continue the second exterior region (at constant $\theta$) to the future interior, which upon analytic continuation $l_{AdS}\rightarrow il_{dS}$, would give the dS$_{2}$ static patch with a boundary at $\theta=0$ at the same time parameter $t$. In this picture, the other bulk fixed point(and the cut-off) hides behind the horizon from the exterior observer. Thus this gluing \textit{naturally} provides the bulk justification on another fixed point which maps to $r=0$ in the (\ref{metric 1}) as observed in \cite{Das:2024mlx}\footnote{See the equation (5.10) of \cite{Das:2024mlx}. However, we have given an interpretation in terms of past horizon, which is clearly \textit{wrong} to our current understanding.}.

From these observations, we may conclude that while the `closed string'  CFT channel with Brown-Henneaux central charge geomtrizes the two sided modular frame to two sided AdS-Rindler, the `open string' channel could be described in the Lorentzian bulk $(r-t)$ plane which includes a single exterior of AdS-Rindler($r,t$) glued with the future exterior of dS$_{2}$ static patch core($r,t$) with a boundary at ($r=0$) or at the pole. We will argue that in the Lorentzian frame, these two patches are connected by a Dirichlet stretched horizon. We will discuss the consequence and naturality of this in section (\ref{sec2.2}), which potentially uncover a dS-BTZ connection as discovered in \cite{Anninos:2011af}. From the `open closed string' duality, we can clearly see that the one-sided `open string' picture contains the information of two-sided `closed string' vacuum and it's extension is further manifested in the isomorphism of two emergent Hilbert spaces as we mentioned before. We will argue that in principle these two channels describe two different CFTs and from a $c\sim \mathcal{O}(1)$ free bosonic CFT in the `open string' channel one can construct the large $c$, large gapped holographic CFT having a GFF limit in `closed string' channel, which we dub as `holographic closed string' channel.

To construct this holographic CFT, we will see that effect of dynamical gravity or backreaction in the AdS-Rindler background will play the pivotal role of fixing the  $\epsilon\sim \mathcal{O}(e^{-S/2})$ as well as geometrize the dual description of edge states through heavy scalar fields in the background. One of the main aim of this note is to find the bulk descriptions of $\mathcal{H}_{edge}$ and $\mathcal{H}_{int}$. Using the effect of dynamical gravity, we can equivalently construct a dual description of one-sided AdS-Rindler background in the presence of stretched horizon with non-vanishing absorption and reflection. This type of  boundary is dubbed as `EXotic stretched horizon' in this note. We will also discuss how the transition from Dirichlet to EXotic stretched horizon in dual `open string' AdS-Rindler picture also capture the non-perturbative effect as a post-Page(time) EFT breakdown. To discuss the corresponding `interior' state in $\mathcal{H}_{int}$, we use dynamical phase transition as the change in vacuum dominance in the holographic `closed string' channel. The geometric dual is described by horizonless conical defect geometry where the non-perturbative effect potentially smooth out the defect by placing a boundary near it. However, we will argue the description should be naturally realized in the interior due to role-reversal of Euclidean space time. In the interior description of `open string' channel, this state can be geometrized by global dS$_{2}$ with $l_{AdS}\rightarrow il_{dS}$, where the defect is mapped to a cut-off near $t=0$. In the context of Floquet CFT, this is naturally realized as the change in Hamiltonian with same conformal vacuum as we will argue. This also potentially uncovers the evolution of single-sided BTZ black hole with a de-Sitter core. In other words, unitarity resolution is implicitly connected to post-Page EFT breakdown, which is also understood as a change in dynamical phases. We study the explicit consequences in de-Sitter core.

Before ending the section, we will give a brief outline of different sections:
\begin{itemize}
    \item In section(\ref{sec1.1}), we review the spectrum of CFT modular Hamiltonian as described in \cite{Das:2026npy}, with a new class of states dubbed as `principle series primaries', which are potentially relevant for de-Sitter physics.
    \item In section(\ref{sec1.2}) and (\ref{sec1.2.1}), we will discuss the corresponding description of microstates of BTZ from the dual description in AdS-Rindler with stretched horizon. In doing so, we also discuss how the effect of gravitational backreaction corresponding to heavy massive scalar in AdS-Rindler space time could be captured from change in normal modes in stretched horizon background. From this observation we will try to construct large $c$ large gapped holographic CFT in the `closed string channel' by fixing $c$ and $\epsilon$. We also construct the dual description of edge states in the same stretched horizon background. We also discuss how the bcc primaries in the shrinking limit of holographic `closed string' channel would manifest post Page unitarity and how it potentially related to dynamical phase transition.
    \item In section(\ref{sec1.3}), we will discuss the microstate correlator in the boundary limit and $\epsilon \rightarrow 0$ limit, which captures holographic `closed string' correlator in semiclassical or large $c$ limit. We also comment on potential HHLL type correlator from the similar limit and will try to argue from stretched horizon construction that why a large $c$ factorization is not visible for such case.
    \item In section(\ref{sec2.1}) we briefly review central aspects of Floquet CFT and dynamical phase transition related to our current context.
    \item In section(\ref{sec2.2}),(\ref{sec2.3}) and (\ref{sec2.3.1}) we further discuss how such dynamical phase transition potentially relates the dynamics of de-Sitter physics from the `open string' channel CFT which resides in the interior region in Lorentzian time.
    \item We end with a discussion in section(\ref{sec2.4}). We also provide relevant details in the appendices (\ref{A}) and (\ref{B}).
\end{itemize}

\textbf{Terminology:}
\begin{itemize}
    \item Holographic `closed string' channel CFT: Large c$(=\frac{3l_{AdS}}{2G_{N}})$ 2d CFT with a large gap in scalar primaries in $c\rightarrow\infty$ limit. Here, we only consider the scalar spectrum in the same shrinking limit. The channel lives at the boundary ($\theta,t$) of AdS-Rindler under modular quantization.
    \item Dual of holographic `closed string' vacuum under modular quantization: two-sided AdS-Rindler geometry ($r,\theta,t$) with trivial interior(ER bridge). The other side of $\theta$ contour should be realized by the second exterior boundary\cite{Das:2024vqe}. Equivalently, we can describe it by one sided BTZ(under image sum of second boundary or the other side of the $\theta$ contour) with non-trivial interior made by dS static patch core.
    \item `open string' channel CFT: $c\sim \mathcal{O}(1)$ free bosonic CFT. In the Lorentzian description, the channel is described by gluing exterior $(r,t)$ plane (or AdS$_{2}$ Rindler) with interior $(r,t)$ plane described by a dS$_{2}$ static patch core.
    \item `Open-closed string' duality: Channel duality for (thermal) BCFT on a thermal cylinder, in particular to the context of modular quantization. The duality between two apriori different bulk $(r,t)$ and boundary $(\theta,t)$ manifold is realized from the equivalent bulk description of modular frames (\ref{metric 1}) and (\ref{metric 2}), where one of the same boundary fixed point is mapped to bulk horizon in two equivalent realization as we mentioned previously. 
    \item `Open string' dual in modular quantization: one-sided AdS-Rindler with a stretched horizon. This is a non-standard description and should not be confused with standard holographic Einstein gravity dual within AdS/CFT. The spectrum of modular quantization  has one to one correspondence with the states constructed in such background\footnote{Except one particular class, which we will dub as `principle series primaries', which might be relevant for interior dS core.}.  The emergent $\mathcal{H}_{edge}$ is described by change in boundary condition on stretched horizon in $\epsilon \rightarrow 0$ limit. In the context of modular quantization, $\mathcal{H}_{edge}$ is described by the localized boundary Hilbert space in the shrinking limit.
    \item The geometric dual of $\mathcal{H}_{int}$: We have interpreted it in terms of dynamical interior dS core, where part of the `open string' channel CFT lives in Lorentzian description.
    \item `Finite $\epsilon$ effect as emergent edge states': Even though the states becomes the part of the Hilbert space(eigenstates of modular Hamiltonian) in $\epsilon \rightarrow 0$ limit, the finite $\epsilon$ effect should be understood as the coefficient for the state, which is cleanly understood for dual bcc primaries in $\mathcal{H}_{int}$.
\end{itemize}
\section{Microstates and perturbative gravitational correction in BTZ}\label{sec1}
\subsection{Spectrum of modular quantization and microstates in dual description}\label{sec1.1}
As noted in \cite{Das:2026npy}, there exists three types of unitary eigenstate spectrum in modular quantization, upon introducing a cut-off around fixed point. However, there also exists another class of unitary eigenstates characterized by principle series representation of SL(2,$\mathbb{R}$). This might be particularly important in the context of de-Sitter physics. 
Before fleshing out the details of the eigenstates, we will briefly review the modular Virasoro algebra(MVA), `open closed string' duality and will discuss the constraint on spectrum from unitarity bound.

\textit{\textbf{Modified Virasoro algebra to modular Virasoro algebra(MVA):}}

Following Tada's explicit construction\cite{Tada:2019rls}\footnote{This type of different SL(2,$\mathbb{R}$) deformed CFT quantization was first pioneered by Ishibashi and Tada in the context of quantizing SSD like Hamiltonian which was dubbed as dipolar quantization\cite{Ishibashi:2015jba}, \cite{Ishibashi:2016bey}.}, we have revisited quantization of modular Hamiltonian on a circle $H_{mod}=\alpha (L_{0}+\bar{L}_{0})+\beta(L_{1}+L_{-1}+\bar{L}_{1}+\bar{L}_{-1})$, after introducing cut-off around fixed points of modular flows in (\cite{Das:2024mlx}-\cite{Das:2026npy}). The central outcome is the appearance of a Virasoro like algebraic structure constructed out of stress tensor eigenmodes of the modular Hamiltonian\footnote{The details of the construction of modes are already presented in \cite{Das:2026npy}.}. It has the following structure:
\begin{align}\label{modified Vir}
    &[\mathcal{L}_{k(n)}^{\epsilon},\mathcal{L}_{k(n')}^{\epsilon}]=(k(n)-k(n'))\mathcal{L}_{k(n)+k(n')}^{\epsilon}+ \frac{c}{12\pi\sqrt{d}}\log\left(\frac{\sqrt{d}}{\beta\epsilon}\right)k(n)(k(n)^{2}+d)\delta_{(k(n),-k(n'))}, \\ 
    & H_{mod} = \lim_{\epsilon\rightarrow 0}\left(\mathcal{L}_{k(0)}^{\epsilon(R)} -\mathcal{L}_{k(0)}^{\epsilon(L)}\right); \; \text{where} \; \mathcal{L}_{k(0)}^{\epsilon(R,L)}\equiv \mathcal{L}_{k(0)}^{\epsilon}|_{\text{contour of integration on side $L,R$}} \nonumber
\end{align}
This is what we call the modified Virasoro algebra with label $k(n)=\frac{n\pi \sqrt{d}}{\log\left(\frac{\sqrt{d}}{\beta\epsilon}\right)}$, with $n\in \mathbb{Z}$. Clearly, such algebra has no SL(2,$\mathbb{R}$) subalgebra and the `Virasoro' modes are labeled by $k(n)$. The interesting part is that such algebra posses an \textit{effective central charge} $c_{eff}=\frac{c\Lambda}{\pi}$. Here $\Lambda=\frac{1}{\sqrt{d}}\log\left(\frac{\sqrt{d}}{\beta\epsilon}\right)$. To make the $c_{eff}$ dimensionless one can shift the generators  by $\mathcal{L}_{k(n)}^{\epsilon} \rightarrow\frac{1}{\sqrt{d}}\mathcal{L}_{k(n)}^{\epsilon}$ and the modes $k(n)\rightarrow \frac{k(n)}{\sqrt{d}}$. 

However, one can also get a standard notion of Virasoro algebra with a deformed generators by rescaling the Hamiltonian as well as the Virasoro modes as described in \cite{Das:2026npy}. After imposing conformal boundary condition at cut-off, the final expression becomes
\begin{align}\label{MVA}
  [\hat{\mathcal{L}}_{n}^{\epsilon},\hat{\mathcal{L}}_{n'}^{\epsilon}]=(n-n')\hat{\mathcal{L}}_{n+n'}^{\epsilon}  + \frac{c}{6}n(n^{2}-1)\delta_{n+n',o}  
\end{align}
This is defined as the MVA with SL(2,$\mathbb{R}$) subpart. Remarkably, the effective central charge reduces to the $c$: $c_{eff} \rightarrow c$. 

\textbf{\textit{`open closed string' duality:}} 

After getting MVA, one can use modular invariance of annulus(or the thermal cylinder with cut-offs) to compute partition function via `open closed string duality'. In other words, the partition function of the modular quantized CFT or the CFT on a (finite) thermal cylinder is computed via transition amplitude between two boundary states in the dual channel. We have seen that the modular invariance is automatically manifested. The details are already given in \cite{Das:2026npy}. Here, we want to note some interesting distinction from the usual open-closed string duality in the literature. 
\begin{itemize}
    \item In the standard notion, the open string Hamiltonian is usually constructed by radial quantization on UHP. Here the `open string' channel is constructed by modular quantization. Using conformal transformation, one can map it to a thermal cylinder where the Euclidean time circle is generated by the `open string' Hamiltonian or one-sided modular Hamiltonian.  

    \item Correspondingly, the Hamiltonian in `closed string' channel, which is the usual Hamiltonian for radial quantization generating time translation on Euclidean cylinder, is also rescaled by a similar constant factor. Hence, to implement the duality, the weight of the Virasoro representation or primary operators of the `closed string' channel must be scaled with the similar factor. 

    \item Initially, if one computes correlators under modular flow with respect to a KMS vacuum(or the conformal vacuum), it reduces to a thermal correlator with temperature $\sqrt{d}$ by the virtue of modular quantization. By utilizing the duality, if one wants to compute the correlators in the same KMS vacuum, once again one obtain thermal correlators with a \textit{rescaled effective} temperature $\frac{\Lambda\sqrt{d}}{\pi}$. We have used this to discuss large BTZ black hole in \cite{Das:2026npy}. Interestingly, while using the duality, the reference KMS vacuum becomes the vacuum of `closed string' channel in the shrinking limit $\epsilon \rightarrow 0$.

    \item The duality also suggests a possibility to construct CFT(with central charge $c$) satisfying Virasoro algebra(in the `closed string channel) from a \textit{new} BCFT\footnote{This is slightly different from the usual BCFT in the presence of conformal boundary condition around fixed point cut-offs of modular flow.} with effective central charge $c_{eff}$ with modified Virasoro algebra (\ref{modified Vir}).
\end{itemize}

\textit{\textbf{Unitarity constraints:}}
We first note that, to obtain the MVA (\ref{MVA}) with SL(2,$\mathbb{R})$ subalgebra, we have shifted the Hamiltonian \cite{Das:2026npy} 
\begin{align}
    \hat{\mathcal{L}}^{\epsilon}_{0} \rightarrow \hat{\mathcal{L}}^{\epsilon}_{0} + \frac{c}{24}\frac{\Lambda^{2}d}{\pi^{2}}
\end{align}

 Similar to radial quantization, we can demand unitarity from the positivity of the norm of normalized eigenstates. If we denote the spectrum of $\hat{\mathcal{L}}^{\epsilon}_{0}$ as $|\Delta_{\epsilon}\rangle$ with eigenvalue $\Delta_{\epsilon}$, by demanding the existence of no negative norm states, we obtain the following:
\begin{align}
    ||\hat{\mathcal{L}}^{\epsilon}_{-1}|\Delta_{\epsilon}\rangle||\geq0 \implies \Delta_{\epsilon}\geq-\frac{c}{12}\frac{\Lambda^{2}d}{\pi^{2}}
\end{align}
Hence the unitary spectrum has lower bound with negative energy eigenstates. For $c\rightarrow \infty$ or $\Lambda \rightarrow \infty$, the unitary spectrum may in principle contain infinitely negative energy states.

\textit{\textbf{Spectrum:}}
To find the spectrum of the BCFT with one-sided modular Hamiltonian, one need to first define the vacuum of modular quantization. As constructed in \cite{Das:2026npy}, we denote it as $|0\rangle_{\epsilon}$. Below we classify the possible eigenstates:
\begin{itemize}
    \item[1.] \textbf{Virasoro eigenstates:} These are constructed out of the following:
    \begin{align}\label{Vac eigen}
        |E\rangle_{0} = \prod_{\{N_{n}\}}\left(\hat{\mathcal{L}}^{\epsilon}_{-k(n)}\right)^{N_{n}}|0\rangle_{\epsilon}
    \end{align}
    Here $k(n)=\frac{n\pi}{\Lambda}$. The vacuum is defined via $\hat{\mathcal{L}}^{\epsilon}_{k(n)}|0\rangle_{\epsilon}=0, \forall n\geq0$. 

    \item[2.] \textbf{Primary eigenstates:} This class of eigenstates are constructed out of mode expansion of primary operators $\mathcal{O}(z,\bar{z})$ in terms of $\mathcal{O}_{k(n),k(n')}$ with same $k(n)$ as defined above:
    \begin{align}
        |E\rangle_{p} = \prod_{\{N_{n,n'}\}}\left(\mathcal{O}_{-k(n),-k(n')}\right)^{N_{n,n'}}|0\rangle_{\epsilon}
    \end{align}
    The vacuum is defined by $\mathcal{O}_{k(n),k(n')}|0\rangle_{\epsilon}=0, \forall (n+n')>0$. 

    \item[3.] \textbf{Mixed eigenstates:} This is constructed out of primaries with Virasoro excitation like $T\mathcal{O},TT\mathcal{O} \dots$, which we denote as follows:
    \begin{align}
        |E\rangle_{n,p} = \prod_{\{N_{n}\},\{N'_{m,m'}\}}\left(\hat{\mathcal{L}}^{\epsilon}_{-k(n)}\right)^{N_{n}}\left(\mathcal{O}_{-k(m),-k(m')}\right)^{N'_{m,m'}}|0\rangle_{\epsilon}
    \end{align}

    \item[4.] \textbf{Boundary scalar primaries:} These are certain heavy \textit{scalar} primaries located at the cut-off surface as observed in \cite{Das:2026npy}. We denote this as the following:
    \begin{align}
        |E\rangle_{ex} = \mathcal{O}_{h,h}(z=z_{+}+\epsilon e^{i\phi_{\epsilon}},\bar{z}=z_{-}+\epsilon e^{-i\phi_{\epsilon}})|0\rangle_{\epsilon}, \; \text{with} \; h\epsilon=\;\text{fixed, while taking}\; \epsilon \rightarrow0 .
    \end{align}
    The eigenvalues of such states are
    \begin{align}
        \Delta_{ex} = \frac{8\beta\Lambda\cos\phi_{\epsilon}}{\pi}h\epsilon = \frac{4\Lambda\sqrt{d}}{\pi}h\epsilon ; \; \text{when} \  \sqrt{d}=2\beta,\phi_{\epsilon}=0
    \end{align}
    We call this Hamiltonian with such special choice of $\sqrt{d}=2\beta,\alpha=0$ as the \textit{special} modular Hamiltonian \footnote{The reason behind the name will be clear while discussing the construction from the Floquet CFT in section (\ref{sec2.1}).}. For this case, $\Lambda\sqrt{d}=\log\left(\frac{2}{\epsilon}\right)$ becomes independent of Hamiltonian parameter $\beta$. This special choice is also relevant for Rindler CFT or finite Lorentzian causal diamond as discussed in \cite{Das:2026npy}. Note that, in $\epsilon \rightarrow 0$, these are the \textit{non-zero eigenmodes} of one-sided modular Hamiltonian. For scalars with $h<<\frac{1}{\epsilon}$, the boundary primaries will become zero modes \cite{Das:2026npy}. In other words, those primaries have zero conformal weight in modular quantization. These $|E\rangle_{ex}$ are the part of $\mathcal{H}_{edge}$ in $\epsilon \rightarrow 0$ limit. 
    
    \item[5.] \textbf{Principle series primaries:} A new class of primaries should also exist if we consider principle series representation of SL(2,$\mathbb{R})$. Even though, primaries under such representation does not belong to unitary representation of Virasoro algebra under radial quantization, MVA can still accommodate those as we can see. In this representation, we can take $h=h_{+}=\frac{1}{2}(1+i\nu'),\bar{h}=h_{-}=\frac{1}{2}(1-i\nu')$\footnote{They are not independent as these are complex conjugates.}. If we compute the commutator of such primaries located at fixed point cut-off with the Hamiltonian along the way of \cite{Das:2026npy}, we end up with
   \begin{align}
        &[\hat{\mathcal{L}}_{0}^{\epsilon},\mathcal{O}(z,\bar{z})]|_{z=z_{+}+\epsilon e^{i\phi_{\epsilon}},\bar{z}=z_{-}+\epsilon e^{-i\phi_{\epsilon}}} \nonumber \\
&   = \frac{\Lambda}{\pi}[(i\sqrt{d}+2\beta\epsilon e^{i\phi_{\epsilon}})h+(-i\sqrt{d}+2\beta\epsilon e^{-i\phi_{\epsilon}})\bar{h}]\mathcal{O}(z,\bar{z})|_{z=z_{+}+\epsilon e^{i\phi_{\epsilon}},\bar{z}=z_{-}+\epsilon e^{-i\phi_{\epsilon}}}  \\
 & \; \; \; \; \;\;\;\;\;\;+\frac{i\epsilon\sqrt{d}\Lambda}{\pi}\left[e^{i\phi_{\epsilon}}\partial_{z}+e^{-i\phi_{\epsilon}}\partial_{\bar{z}}\right]\mathcal{O}(z,\bar{z})|_{z=z_{+}+\epsilon e^{i\phi_{\epsilon}},\bar{z}=z_{-}+\epsilon e^{-i\phi_{\epsilon}}} \nonumber \\
 & \approx -\frac{\Lambda\sqrt{d}\nu'}{\pi}\mathcal{O}(z,\bar{z})|_{z=z_{+}+\epsilon e^{i\phi_{\epsilon}},\bar{z}=z_{-}+\epsilon e^{-i\phi_{\epsilon}}}\; \text{in} \; \epsilon\rightarrow 0
    \end{align}
    Remarkably, following the unitarity bound\footnote{It is clear that $\nu'$ can not be arbitrary large in the Unitary Hilbert space.}, such real and negative weight primaries might be present in the Unitary Hilbert space of modular quantization. We will denote such eigenstates as the following:
    \begin{align}
      |E\rangle_{d} = \mathcal{O}_{h_{+},h_{-}}(z=z_{+}+\epsilon e^{i\phi_{\epsilon}},\bar{z}=z_{-}+\epsilon e^{-i\phi_{\epsilon}})|0\rangle_{\epsilon}, \text{with} \; \nu' \leq\frac{c}{12}\frac{\Lambda\sqrt{d}}{\pi}
    \end{align}
   One can clearly see that these principle series boundary primary states would not \textit{directly} contribute to microcanonical counting of modular quantization due to it's explicit negative weights. However, from the mode expansion of such primaries at finite $\epsilon$, one can construct highly excited state at the energy silver of $E=|\Delta_{\epsilon}|$, which might still contribute to the microstate counting. As in \cite{Das:2026npy}, one can show the mode expansion of such primaries are $\mathcal{O}_{d}\propto\epsilon^{-2\nu}\sum_{k}\mathcal{O}_{d}^{k,k}$. Hence, using $\mathcal{O}_{d}^{k,k}|0\rangle_{\epsilon}=0$ for $k>0$, one may in principle construct states with the energy silver of microcanonical energy. Since we have explicitly used `open closed string' duality to obtain the entropy from CFT side, the existence(if any) of non-vanishing negative weight primaries would set an obstruction for unitary `closed string' channel with scalar primaries satisfying the bound. By definition, the primaries with $h_{\pm}=\Delta\pm i\nu'$\footnote{More generally any such $h_{\pm}=\frac{d-1}{2}\pm i\nu'$, with $d$ to be dimension of dS$_{d\geq 3}$ will also reduce to same class of states. These are relevant for massive dS scalars with $\nu'=ml_{dS}$, see for instance \cite{Anninos:2011af}.} should not be present in the Unitary representation of radially quantized CFT Hilbert space. In the present context of this note, one justification for the presence of such principle series scalars could be present in the dS core of single-sided BTZ, which is obtained by analytic continuation of second exterior of AdS-Rindler as we mentioned and will be reviewed in section (\ref{sec2.2}). In this context, such modes are associated to scalar masses upon analytic continuation of heavy mass in AdS-Rindler $M^{2}l^{2}_{AdS}\rightarrow -m_{dS}^{2}l^{2}_{dS}$\footnote{Here $M$ is the mass of heavy scalar in holographic description of BTZ or AdS-Rindler as we will later introduce.}. It will be an interesting future problem to take an `intrinsic' approach to dS, where one should explicitly compute worldline correlators for polar observer directly in the interior `open string' channel with Dirichlet stretched horizon and match it with the same of worldline correlator of dS in the presence of ingoing boundary condition. For such case, the unitarity bound on mass $\nu=ml_{dS}$ would reduce to $m\leq \mathcal{O}(S_{m}/l_{dS})\sim\mathcal{O}(\frac{1}{G_{N}})$. In a similar way to the present note, one may argue that the gravitational backreaction effect in the presence of heavy scalar mass in dS is only visible when $\nu = ml_{dS}=\mathcal{O}(e^{S_{m}})$. Fortunately, this is much larger than the restricted Unitarity bound of $\mathcal{O}(S_{m})$. 
   
   On the other hand, if we define such $\Delta_{d}$ as the analytically continued version of boundary primaries $\Delta_{ex}$ in AdS, there will be a much restricted range on $\nu'=m_{dS}l_{dS}$. For that case, $\nu \sim \mathcal{O}(1)$, or the (negative)weight of the primary $\Delta_{d}\sim \mathcal{O}(S)$ in modular quantization. In this context, these principle series boundary primaries should have some interpretation in terms of gravitational degress of freedom in dS. This is argued from the AdS-Rindler picture which we will discuss in the present note. We expect, this might have some connection to dS physics.
   
   Nevertheless, the main purpose of this note is to study `open string' channel for AdS more closely to find how gravitational degrees of freedom is encoded within stretched horizon boundary condition as well as the boundary scalar primaries.  
\end{itemize}
\subsection{Description of microstates in AdS and backreaction} \label{sec1.2}
\textbf{\textit{`Open closed string' duality and mapping of boundary condition:}} Using `open-closed string' duality, one obtain the thermal entropy of a CFT under modular quantization \cite{Das:2026npy}
\begin{align}
    Z^{\{ab\}}_{\tau} =  Tr_{\mathcal{H}_{\epsilon}^{\{ab\}}}e^{2\pi i \tau\hat{\mathcal{L}}^{\epsilon}_{0}} = \langle b|e^{-2\Lambda\sqrt{d}H_{c}}|a\rangle
\end{align}
Here the conformal boundary condition $\{ab\}$ determines which conformal boundary states will contribute to the `closed string' channel. Importantly, it will generically add boundary entropy contributions to the thermal entropy in $\epsilon\rightarrow 0$ limit. The final expression of thermal entropy at $\epsilon \rightarrow 0$ limit is
\begin{align}
 S_{th}=\frac{c}{3}\Lambda\sqrt{d} + g_{a}+g_{b}   
\end{align}
Here, $g_{a,b}$ are the boundary entropy term. Correspondingly, one could compute the microcanonical entropy at the energy silver of modular quantization spectrum $\Delta^{micro}_{\epsilon}=\frac{c\Lambda^{2}d}{12\pi^{2}}$, which gives an extra log(S$_{BH}$) correction term. In particular, $S_{micro}=S_{th}-\frac{3}{2}\log S_{BH}$. As argued by Lin in \cite{Lin:2026wvf}, if one restricts to the vacuum Ishibashi state\footnote{See also \cite{Lin:2017uzr}-\cite{Wong:2022eiu} for further references on such construction in the context of entanglement entropy. Such vacuum Ishibashi state is referred to as the `entanglement brane' or E-brane \cite{Wong:2022eiu}.} or $|a\rangle=|b\rangle=|0\rangle\rangle$, the boundary entropy term will be vanished. This is constructed out of Ishibashi state with identity sector or Virasoro modes $L_{-n}^{\zeta}|0\rangle$ with $n\geq 2$\footnote{The formal definition of $L^{\zeta}_{n}$ is given in \cite{Das:2026npy}.}, satisfying the conformal boundary condition. In other words, this suggests that except identity, there would not be any bcc primaries at fixed points in the `closed string' channel after taking the shrinking limit due to the `closed string' vacuum dominance in the partition function. This is correct as long as one assume the large gap in the `closed string' spectrum. However, if one still try to capture the so-called non perturbative effect above the mass gap or the effect of boundary primaries in `open string' channel, one must add certain primary Ishibashi state with very small weight as we will argue.  Purely from the `open closed string' duality, we will try to argue which microstates in `open string' channel would correspond to vacuum Ishibashi state or the other primary Ishibashi states. After all, the channel duality in BCFT describes a map between a conformal boundary condition in the `open string' channel(including the boundary Hilbert space) to a physical Cardy boundary state(or certain linear combination of Ishibashi states) in the `closed string' channel. The existence of states in boundary Hilbert space $|E\rangle_{ex}$ in the spectrum of microstates for a given conformal boundary condition, clearly suggests the existence of bcc primaries with exponentially small(in entropy) weight in the `closed string' channel as a part of physical boundary or Cardy state in the shrinking limit. 

\textbf{\textit{AdS-Rindler description of microstates:}} To discuss the corresponding microstates in this `open string' channel description , we will only focus on the first four classes of eigenstates at the energy cut-off $\Delta^{micro}_{\epsilon}$.  The first three classes of microstates could also be obtained by quantizing free scalar fields in Dirichlet stretched horizon background of AdS$_{3}$ Rindler $(r,t,\psi)$. However, as we argued in \cite{Das:2026npy}, the normal mode spectrum $\omega_{n}$ is fixed by the boundary condition at $r=r_{h}+\epsilon$ and $r\rightarrow \infty$. This explicitly suggests that the normal modes $\omega_{n}$ might be independent of angular momentum $J$ corresponding to boundary coordinate $\psi$. This is also argued in \cite{Burman:2023kko} through a cut-off on $J$ i.e. $J_{cut}$, for which the dependence of $J$ in the $\omega_{n,J}$ could be neglected\footnote{See for instance a scaling of $J_{cut} \propto r_{h}$ as described in \cite{Das:2026npy}.}. Hence one can work with a fixed angular momentum sector This also defines an one-to one relation with spectrum of CFT under modular quantization which is defined by the modified Virasoro label $k(n)$. Hence to extract the normal modes in the presence of heavy massive scalar, we only consider fields restricted to constant $\psi$ slice, or equivalently a fixed angular momentum(say, $J=0$) sector. In more details, consider the mode expansion of free scalar field with mass $m$
\begin{align}
    \phi(r,t)
    =
    \frac{1}{\sqrt{r}}
    \sum_{\omega}
    \;
    e^{-i\omega t}
    \phi_{\omega}(r).
\end{align}

\textit{\textbf{Normal modes:}} As discussed in \cite{Soni:2023fke}, the normalizability of the fields at the boundary of AdS$_{2}$ slice as well as the Dirichlet boundary condition at $r=r_{h}+\epsilon$ would fix the discrete normal mode frequency $\omega_{n}$. 
In \cite{Gayari:2026jwn}, an explicit expression for low lying normal modes with probe mass $m<<\frac{1}{G_{N}}$ have been discussed. Before coming back to this, we first discuss the constraints on Dirichlet stretched horizon boundary condition on field $\phi$. Following \cite{Burman:2023kko}, from the condition $\phi(r=r_{h}+\epsilon)=0$ and normalizability at $r \rightarrow \infty$, we end up with
\begin{align}
    -\left(\frac{2\epsilon}{r_{h}} \right)^{i\omega}\frac{\Gamma(1+\nu)\pi\csc[(1-i\omega)\pi]}{\Gamma(1+i\omega)\Gamma^{2}\left(\frac{1}{2}(1-i\omega+\nu)\right)} + \frac{\Gamma(1+\nu)\pi\csc[(1-i\omega)\pi]}{\Gamma(1-i\omega)\Gamma^{2}\left(\frac{1}{2}(1+i\omega+\nu)\right)} = 0
\end{align}
Here, we denote $\frac{\omega l_{AdS}^{2}}{r_{h}} \rightarrow \omega$ to avoid cluttering. At the end, in the expression of $\omega$, we will substitute the $r_{h},l_{AdS}$ dependence. Also we denote $\nu=(1+m^{2})$. Here $m$ is the scalar mass in Dirichlet stretched horizon background. This can be further simplified to the following identity:
\begin{align}\label{D-brane}
    2Arg\left[\Gamma(i\omega)\right] + 4Arg\left[\Gamma\left(\frac{1}{2}(1-i\omega+\nu)\right)\right] = \omega\log\left(\frac{2\epsilon}{r_{h}}\right)+(2n-1)\pi; \; n\in \mathbb{Z}
\end{align}
Note that, here by definition the  stretched horizon cut-off $\epsilon$ is same as the CFT fixed point cut-off $\epsilon$. 

In \cite{Gayari:2026jwn}, the authors find a solution of $\omega_{n}$ by considering low lying spectra $\omega<<1$ as well as probe mass limit $m<<\frac{1}{G_{N}}$. It takes the following form:
\begin{align}\label{low-lying}
\omega_{n}^{L} \approx \frac{2n\pi r_{h}}{l_{AdS}^{2}\left(2\log\left(\frac{r_{h}}{2\epsilon}\right)-2\psi(\frac{\nu}{2})-2\gamma\right)}, \; n\in \mathbb{Z}
\end{align}
Here $\gamma$ is the Euler-Mascheroni constant and $\psi$ is the Digamma function. For $\nu \sim \mathcal{O}(1)$, one can ignore it and get the universal low-lying spectrum of $\omega_{n}$ as
\begin{align}
  \omega_{n}^{L}\approx  \omega_{s} = \frac{n\pi r_{h}}{l^{2}_{AdS}\log\left(\frac{r_{h}}{2\epsilon}\right)}
\end{align}
Here we have defined $\omega_{s}$ as the normal mode spectrum for massless scalars in the same Dirichlet stretched horizon background. As observed in \cite{Das:2024mlx}-\cite{Das:2026npy}, quite remarkably this normal mode frequency matches with the Virasoro and primary mode expansion label $k(n)$ once we take $\frac{\sqrt{d}}{\beta}=\frac{r_{h}}{2}$. Note that, in \cite{Das:2026npy}, we have used $\frac{\pi r_{h}}{l_{AdS}}=\Lambda\sqrt{d}$ in describing the BTZ black hole. This factor comes purely by using `open closed string' duality, in which one need to rescale the Hamiltonian with $\frac{\Lambda}{\pi}$. Consistently, for that case, one need to rescale $\sqrt{d} \rightarrow \Lambda\sqrt{d}$ which gives the effective temperature. Nevertheless, this matching will further motivate us to construct microstates of BTZ from such equivalent wedge description dictated by modular quantization. 

However, for heavy massive scalars $\nu \sim \frac{1}{G_{N}}$, one can not ignore the mass dependence in normal mode frequency. Since, from microcanonical entropy, we have fixed $\log\left(\frac{r_{h}}{2\epsilon}\right) \propto S_{BH}$\footnote{This was argued for microstates obtained from single massless scalar in stretched horizon background. See also \cite{Gayari:2026jwn} for discussion on adding species numbers. However, here we have counted the exact microstates from the dual CFT in modular quantization \cite{Das:2026npy}. Our primary goal is to characterize the other microstates from massive free scalars in `open string' dual of AdS-Rindler with stretched horizon.}, the heavy mass limit is defined as
\begin{align}
   \frac{ \psi\left(\frac{\nu}{2}\right)}{\log\left(\frac{r_{h}}{2\epsilon}\right)}=\text{fixed}<1
\end{align}
If we analytically continue the low-lying $\omega$ spectrum to heavy mass high-lying limit, one would end up with
\begin{align}\label{backreacted}
    \omega_{n}^{H} \approx \omega_{s}\left(1+ \frac{ \log\left(\frac{\nu}{2}\right)}{\log\left(\frac{r_{h}}{2\epsilon}\right)}\right)
\end{align}
Here we have used asymptotic limit of Digamma function $\lim_{z\rightarrow \infty}\psi(z) \sim \log(z)$. However, apriori it is not clear whether such analytic extension to this limit exists at all. We will argue now that indeed it exists. We will now solve (\ref{D-brane}) explicitly in a limit $\nu>>\omega>>1$ and we will recover the same expression (\ref{backreacted}). 

In the asymptotic limit $z\equiv x+iy \rightarrow \infty$ and $|Arg(z)|<\pi$, one could expand the following \footnote{I thank Chethan Krishnan and Vaibhab Burman for a reference on this while discussing \cite{Burman:2023kko}.}
\begin{align}
\lim_{x,y \rightarrow \infty}Arg(\Gamma(x+iy)) = \frac{y\log(x^{2}+y^{2})}{2}+\left(x-\frac{1}{2}\right)Arg(x+iy)-y-\frac{y}{12(x^{2}+y^{2})}+\mathcal{O}(\frac{1}{x^{3}},\frac{1}{y^{3}})
\end{align}
In the limit $\nu>>\omega>>1$, after some simple algebraic manipulation, (\ref{D-brane}) reduces to
\begin{align}
    -\omega\log\left(1+\frac{\nu^{2}}{\omega^{2}}\right) + \omega\log4 + 2\nu Arg\left[\frac{1}{2}(1+\nu-i\omega)\right] = \omega\log\left(\frac{2\epsilon}{r_{h}}\right)+2n\pi 
\end{align}
In the limit of our interest, it is clear that $Arg\left[\frac{1}{2}(1+\nu-i\omega)\right] \rightarrow 0$. Hence finally after restoring the $(r_{h},l_{AdS})$ dependence, we obtain
\begin{align}
    \omega_{n}^{H} \approx \frac{n\pi r_{h}}{l_{AdS}^{2}\left(\log\left(\frac{r_{h}}{2\epsilon}\right)-\log\nu\right)} = \omega_{s}\left(1+ \frac{ \log\nu}{\log\left(\frac{r_{h}}{2\epsilon}\right)}\right)
\end{align}
\textit{\textbf{Connection to gravitational backreaction:}} Since $\log\left(\frac{r_{h}}{2\epsilon}\right) \propto \frac{l_{AdS}}{G_{N}}$, the correction term in the normal mode is proportional to $G_{N}\log\nu$. If we compare this with $\mathcal{O}(G_{N})$ correction due to backreaction \footnote{In the `closed string' channel with holographic dual, the standard gravity description is expected to be understood in the $\epsilon \rightarrow 0$ or $G_{N} \rightarrow 0$ limit.}, then $\nu \sim \mathcal{O}(e^{\frac{l_{AdS}}{G_{N}}})$ or $\nu \propto \frac{1}{\epsilon}$. Remarkably, this has exact same scaling for non-zero edge mode scalar boundary primaries, for which $h_{o}\epsilon \sim \mathcal{O}(1)$. However, in the present description, such heavy massive scalar field lives in the Dirichlet stretched horizon background and it is not directly related to boundary heavy primaries\footnote{We will discuss the corresponding description of boundary primaries in the subsequent section.}. Rather we should think of these as heavy bulk operators in the Hilbert space of modular quantization. To make it more directly comparable with the gravitational backreaction, we may rewrite
\begin{align}
    \omega_{n}^{H} \approx  \omega_{s}\left(1+ \frac{ \log\nu}{\log\left(\frac{r_{h}}{2\epsilon}\right)}\right) =\omega'_{s}\equiv \omega_{s}(r_{h}'); \; \text{where} \; r_{h}' = r_{h}(1+aG_{N}M)
\end{align}
Here $a$ is a constant depending on exact scaling of mass factor in the backreacted geometry where the radius of the background is shifted from $r_{h}\rightarrow r_{h}'$. $\omega_{n}^{H}$ is the shifted normal mode in the same Dirichlet stretched horizon background due to the presence of heavy massive scalar. In other words, $\omega_{s}(r_{h}')$ is the usual normal mode in a Dirichlet stretched horizon background with a new radius $r_{h}'$. $M$ should be thought of as heavy massive object of $\mathcal{O}(\frac{1}{G_{N}})$, which backreacts the AdS-Rindler geometry in the gravitational dual description of `closed string' vacuum. This is explicitly comparable to shockwave geometry \cite{Shenker:2013pqa} after translating it into Kruskal coordinate in the AdS-Rindler. In the `open string' description, the criterion for backreaction will be given by $\frac{\log h_{o}}{\log\frac{2}{\epsilon}}<1$, which follows after setting $\sqrt{d}=2\beta$. Since $-\log\epsilon>>\log r_{h}$, we can always write $\log\left(\frac{r_{h}}{2\epsilon} \right)\approx \log(\frac{2}{\epsilon})$. We can always ignore $\log r_{h}$ part in the $\epsilon \rightarrow 0$ or small $\epsilon$ limit\footnote{This is similar to avoid $J$-dependence in the normal mode spectrum having a cut-off $J_{cut}\propto r_{h}$.}. This translates to $h_{o}\epsilon<2$. Apparently, there is a mismatch of scaling between $M$ and $\nu$. In other words, $M$ must be dual to some scalar primary $h_{c}$ of dual holographic CFT which lives in the `closed string' channel. This scaling can be explicitly understood by `open-closed string' duality as we will argue now, for which two different channel should describe two different CFT while incorporating backreaction. In other words, we want to construct a holographic CFT from the duality.

\textbf{\textit{Fixing $c, \epsilon$ via Unitarity at Page time and gravity in the `closed string' channel:}}

As we mentioned earlier, one of the remarkable features of the modular quantization is the appearance of one-copy of modified Virasoro algebra with Virasoro label $k(n)$ in `open string channel' with an effective central charge $c_{eff}=\frac{c\Lambda\sqrt{d}}{\pi} \propto S_{BH}$. Using this freedom, we want to ask whether we can find a CFT with $c \sim \mathcal{O}(1)$ and $\Lambda\sqrt{d}\propto S_{BH}$, which consistently describe the gravity description in dual `closed string' channel with a holographic CFT.

From the above discussion, it is clear that if we consider backreaction effect in AdS-Rindler, we must incorporate scalar fields of mass $\nu \propto \frac{1}{\epsilon}$ in the stretched horizon picture. Here we have already assumed $\epsilon \propto e^{-\frac{l_{AdS}}{G_{N}}}$, which was used in \cite{Das:2026npy} for microcanonical entropy counting. However, we can also see the similar scaling appears if we demand Unitarity restoration after Page time\footnote{See \cite{Maldacena:2001kr}, \cite{Page:1993df}-\cite{Almheiri:2020cfm} for various argument on this.}. Since, it is expected that modular quantization is relevant for \textit{near horizon Rindler CFT} description of any non extremal black holes, we may use this as a universal scale. From the duality, we can see an explicit breakdown by considering the geodesic for a massless probe particle in dual `open string' or AdS-Rindler picture. The time it will take to reach the stretched horizon is $2r_{h}|t|=\log\frac{2r_{h}}{\epsilon}\sim \Lambda\sqrt{d}$. Hence setting the Page time will fix $\Lambda\sqrt{d}=\frac{S_{BH}}{2}$. This formally suggests, there will be a breakdown of bulk EFT in the `closed string' or gravity picture after Page time. Since, the entropy $S_{BH}=\frac{c}{3}\Lambda\sqrt{d}$, we get $c=6$ in the `open string' channel. However, if we relax the `Page time' to be $\mathcal{O}(S_{BH})$, we would still get $c\sim \mathcal{O}(1)$ CFT. We are not claiming that it has to be fixed exactly $c=6$. Using some other rigid conditions, we may fix it.

However, the holographic `closed string' channel has $c=\frac{3l_{AdS}}{2G_{N}}$ and $\Lambda\sqrt{d}=\frac{\pi r_{h}}{l_{AdS}}$. By definition, it must behave like a generalized free field(GFF) in $c \rightarrow \infty$ and also it should have a non-trivial HHLL correlators \cite{Fitzpatrick:2014vua} in $c \rightarrow \infty$ for $h_{H}>\frac{c}{24}$ \footnote{Below the BTZ threshold, the same correlator shows no non trivial time dependence.}. On the other hand, the holographic CFT requires a large gap in the spectrum. We will show that all these features could be obtained if we consider $c=6$ or more generally $c\sim \mathcal{O}(1)$ CFT made out of free massless bosons in the `open string' channel. We will comment on the $\mathcal{O}(\frac{1}{c})$ correction of scalar interaction part later. For now, we will show how a large gap can be obtained from modular quantization.

We also would like to mention that the limit $\epsilon \rightarrow 0$ in the `open string' picture dictates a \textit{double scaling limit} in the holographic `closed string' channel. 
\begin{align}\label{central charge scaling}
    \underbrace{\epsilon \rightarrow 0\equiv S_{BH}\rightarrow \infty}_{\text{`open string'}} \implies \underbrace{G_{N}\rightarrow 0, \frac{r_{h}}{l_{AdS}}\rightarrow \infty}_{\text{holographic `closed string'}}
\end{align}

By using the duality, we have a rescaled Hamiltonian in the `closed string' channel \cite{Das:2026npy}
\begin{align}\label{closed Ham}
    H_{c}=\frac{2\Lambda\sqrt{d}}{\pi}(L_{0}+\bar{L}_{0}-\frac{c}{12})
\end{align}
By the construction of the duality, we must have same primary operators on these two channel having same weight. 
As we summarized before, the only \textit{boundary primaries} with non-zero weight appeared in the `open string' channel(with $\sqrt{d}=2\beta$) corresponds to the eigenvalue $\Delta_{\epsilon} = \frac{4\Lambda\sqrt{d}}{\pi}h_{o}\epsilon$, with $h_{o}\epsilon \geq \mathcal{O}(1)$. Correspondingly, in the `closed string' channel they correspond to the bcc operator which in the shrinking limit correspond to scalar primaries living in $\mathcal{H}_{int}$. By definition, the primaries in the `closed string' channel will have the dimension $\Delta_{c}=\frac{4\Lambda\sqrt{d}}{\pi}h_{c}$ due to the scaling factor $\frac{2\Lambda\sqrt{d}}{\pi}$ in the Hamiltonian (\ref{closed Ham}). However, we must note that the scaling will be different in two different channel due to (\ref{central charge scaling}). Hence we should translate the weights of boundary primaries $h_{o}$ and bcc primaries $h_{c}$ in terms of $S_{BH}$:
\begin{align}
    \Delta_{\epsilon} = \frac{2S_{BH}}{\pi}h_{o}\epsilon; \; \Delta_{c}=\frac{12S_{BH}}{c\pi}h_{c}
\end{align}
By equating them, we obtain:
\begin{align}
    h_{c}=\frac{c}{6}h_{o}\epsilon, \; h_{o}\epsilon\geq \mathcal{O}(1); \; \text{here}\; c=\frac{3l_{AdS}}{2G_{N}}
\end{align}
We will argue that the boundary primaries will have `open string' dual for which light probe correlators will show non-thermal behavior due to the change of boundary condition at stretched horizon. This can be understood from large $c$ HHLL correlator\footnote{However, in literature, only the closed form expression for Virasoro identity block is known.} above $h_{c}>\frac{c}{24}$. Also, one must have zero weight primaries in the $\epsilon \rightarrow 0$ limit for which $h_{o}\epsilon\leq \mathcal{O}(1)$. By considering these two facts, we will conclude that 
\begin{align}
    h_{o}\epsilon \geq \frac{1}{4}, \; \text{such that}\; h_{c}\geq \frac{c}{24}
\end{align}
Hence there will be large gap below $h_{c}<\frac{c}{24}$ bcc primaries. By definition, only bcc primaries including the vacuum will contribute to the thermal correlators of modular quantization. 

We also note that, the above discussion on fixing $\epsilon$ is also true for modular Hamiltonian with generic $\alpha,\beta$, for which the scaling of $h_{o}\epsilon, h_{c}$ will be changed. One can still construct a large $c$, large gapped CFT from a $c\sim \mathcal{O}(1)$ CFT.

From these observations, we have argued that \textit{dynamical gravity in the AdS-Rindler or change in normal mode frequency in the dual `open string' channel leads to the construction of large $c$, large gapped (bosonic) holographic boundary CFT from modular quantization of $c\sim \mathcal{O}(1)$ free bosonic CFT. The another remarkable feature of modular quantization is that, whatever CFT we take with unbounded or large primary spectrum, the duality already manifests a gap in the spectrum of `closed string' (in $\epsilon \rightarrow 0$ limit) due to the appearance of zero-weight primaries in the `open string' channel.}


\textit{\textbf{Comment on backreaction:}}
We should note that, such backreaction effect is meaningful until $\log\left(\frac{r_{h}}{2\epsilon}\right)>\log\nu$ or, $h_{o}\epsilon <2$. Otherwise, the \textit{deformed} normal mode spectrum has a breakdown. By the virtue of channel duality, we expect this gives a criterion upto which an effective gravity description is valid\footnote{Beyond it, the normal mode spectrum become negative and hence unphysical.}. Also, the scaling of such heavy massive bulk operators in Dirichlet stretched horizon background(in AdS-Rindler) has exact same scaling for boundary operators corresponding to edge modes. From the modular quantization perspective, this is also realized via GNS Hilbert space construction as in \cite{Das:2026npy}, which provides a sense of `state operator correspondence'\footnote{The importance of state-operator correspondence in a theory of quantum gravity is beautifully explained in \cite{Witten:2015mec}.}. In other words, the backreaction is equivalently encoded within the change in stretched horizon boundary condition. Here, the dual CFT description of gravitational backreaction could be understood as \textit{local operator quench} with heavy local bulk scalar primary operator in holographic `closed string' channel \cite{Caputa:2026hxt}. Correspondingly, in the same holographic `closed string' channel, a primary state can be constructed from such local operator, which is only described by bcc primary state $|h\rangle$ in the shrinking limit $\epsilon \rightarrow 0$. This is also guaranteed by usual state-operator correspondence in radial quantization\footnote{The only crucial distinction is that, the `closed string' primaries as well as the vacuum in the modular quantization is constructed from the shrinking limit of Ishibashi states.}. Those states, can be geometrized in the dual AdS via boundary gravitons. Hence, those states are not the same as local operator quench.

\subsubsection{States and microstates:}\label{sec1.2.1}

To describe the microstates of the single sided BTZ in the dual `open string channel' with stretched horizon background, we must maintain the following three points:
\begin{itemize}
    \item As we have mentioned earlier, the vacuum of modular quantization is defined by 
    \begin{align}
        \hat{\mathcal{L}}_{k(n)}|0\rangle_{\epsilon} = 0; \ ; \mathcal{O}_{k(m),k(m')}|0\rangle_{\epsilon} = 0; \; \forall n\geq 0, \; (m+m')\geq 0; \; k(n) \equiv\frac{n\pi\sqrt{d}}{\log\left(\frac{\sqrt{d}}{\beta\epsilon}\right)}
    \end{align}
    This mode expansion is true for any primaries or modular Virasoro module and hence the definition of vacuum is also same. 
    \item We have identified, $k(n)=\omega_{s}$ in the stretched horizon picture. Hence, to describe the unique stretched horizon vacuum in the dual description $|0\rangle_{SH}$, one may use mode expansion of free scalar fields with normal mode spectrum $\omega_{s}$.
    \item In \cite{Burman:2023kko}, the microcanonical entropy of the BTZ has been obtained in stretched horizon background by considering partition function of free massless scalars with normal modes $\omega_{s}$ \footnote{This is originated from the t'hooft's pioneering brick wall construction\cite{tHooft:1984kcu} on computing black hole entropy from exterior QFT degrees of freedom. See also related works inspired from this \cite{Mukohyama:1998rf}-\cite{Iizuka:2013kma}.}. However, from modular quantization of CFT, we know there exists a larger classes of microstates within a microcanonical energy silver dual to mass of the BTZ. All those states must be constructed from same mode expansion $k(n)$ as we just mentioned. Hence, to make an one-to-one correspondence with the `open string' dual picture, all the other microstates in the corresponding microcanonical energy silver should also have same normal mode frequency $\omega_{s}$. We will see the explicit consequences.
\end{itemize}
By these three conditions, we can construct the vacuum as well as all the microstates accordingly. In the following we will discuss Hilbert space mode expansion for massless as well as light and heavy massive free scalars in the dual stretched horizon background of AdS$_{3}$-Rindler.
\begin{itemize}
    \item[1.] \textbf{Massless free scalars:} Consider free massless scalars $\phi_{0}$ in the Dirichlet stretched horizon background with the following mode expansion:
    \begin{align}
        \phi_{0}(r,\theta,t) = \sum_{n}\sum_{J=-J_{cut}}^{J_{cut}}\frac{1}{\sqrt{4\pi\omega_{s}}}\left[a_{\omega_{s}}e^{-i\omega_{s}t}e^{iJ\theta}\phi^{0}_{n,J}(r)+a^{\dagger}_{\omega_{s}}e^{i\omega_{s}t}e^{-iJ\theta}\phi^{0}_{n,J}(r)\right]
    \end{align}
    The stretched horizon vacuum $|0\rangle_{SH}$ is defined as
    \begin{align}
        a_{\omega_{s}}|0\rangle_{SH} = 0
    \end{align}
    This is consistent with the CFT construction of $|0\rangle_{\epsilon}$. Correspondingly, the microstates one can construct as \cite{Burman:2023kko}, \cite{Das:2026npy}
    \begin{align}
        |N\rangle_{0} = \prod_{n,J}\frac{1}{\sqrt{N_{n}!}}(a^{\dagger}_{\omega_{s}})^{N_{n}}|0\rangle_{SH} \sim |E\rangle^{mi}_{0}; \; \text{with} \; M_{BTZ}=\sum_{n,J}N_{n}\omega_{s}
    \end{align}
    In \cite{Burman:2023kko}, \cite{Das:2026npy} \footnote{The slight modification of \cite{Burman:2023kko}, which includes certain scaling of $\epsilon$ as well as the role of boundary cut-off to explain $J_{cut}$ have been made in \cite{Das:2026npy}.}, it has been explicitly shown that in $\epsilon \rightarrow 0$ limit, two point microstate correlators in the boundary limit exactly reproduces Hartle-Hawking-Israel(HHI) correlator for BTZ after doing the image sum of boundary coordinate\footnote{See also a similar discussion for exact bulk HHI correlator \cite{Burman:2024egy}.}. This is also derived by `open-closed string' duality in dual boundary CFT where the holographic `closed string' channel vacuum would reproduce the same HHI correlator. This is consistent with the identification of `closed string' vacuum to the HHI state, which was reinterpreted as vacuum for the `infalling' observer in Kruskal time\footnote{Since the time in `closed string' channel is formally described by Eddington–Finkelstein radial coordinate $\theta$, which is related to Kruskal time by a coordinate change.} in \cite{Das:2026npy}.

    \item[2.] \textbf{Free scalars with light probe mass:} One can also consider free light massive scalars $\phi_{L}$ with the following mode expansion:
    \begin{align}\label{light probe}
        \phi_{L}(r,\theta,t) = \sum_{n,J}\frac{1}{\sqrt{4\pi\omega_{n}^{L}}}\left[b_{\omega_{n}^{L}}e^{-i\omega_{n}^{L}t}e^{iJ\theta}\phi^{L}_{n,J}(r)+b^{\dagger}_{\omega_{n}^{L}}e^{i\omega_{n}^{L}t}e^{-iJ\theta}\phi^{L}_{n,J}(r)\right]
    \end{align}
We have already argued that $\omega^{L}_{n}\sim \omega_{s}$ in the Dirichlet stretched horizon background in the probe mass limit. Thus, the definition of vacuum will also be similar:
\begin{align}
    b_{\omega_{s}}|0\rangle_{SH} = 0
\end{align}
Similarly, the microstates corresponding to such scalars will be
\begin{align}
   |N\rangle_{L} = \prod_{n,J}\frac{1}{\sqrt{N_{n}!}}(b^{\dagger}_{\omega_{s}})^{N_{n}}|0\rangle_{SH} \sim |E\rangle^{mi}_{p}; \; \text{with} \; M_{BTZ}=\sum_{n,J}N_{n}\omega_{s} 
\end{align}
The correlators of such probe scalars within such states will again reproduce the HHI correlator which one can check as in \cite{Das:2026npy}. One can view these states as the dual of $|E\rangle_{p}$ constructed from modular quantization. This further tells why this class of states should also correspond to Vacuum Ishibashi state\footnote{One may try to argue this as light primary Ishibashi state which in the shrinking limit should correspond to factorized vacuum correlator for probe scalars or the boundary HHI correlator. However, we have previously argued that there indeed exist a large gap in the primary spectrum and thus the absence of any other light primary Ishibashi state.}, which in the shrinking limit reduces to `closed string' vacuum or dual HHI state.

\item[3.] \textbf{Heavy massive scalars:}  Next we consider the scalars $\phi_{H}$ with frequency $\omega_{n}^{H}$ as defined earlier, which gives a correction to $\omega_{s}$ and describes gravitational backreaction in dual AdS-Rindler. We can similarly find the following mode expansion in the Dirichlet stretched horizon background:
\begin{align}
    \phi_{H}(r,t,\theta) = \sum_{n,J}\frac{1}{\sqrt{4\pi\omega_{n}^{H}}}\left[c_{\omega_{n}^{H}}e^{-i\omega_{n}^{H}t}e^{iJ\theta}\phi^{H}_{n,J}(r)+c^{\dagger}_{\omega_{n}^{H}}e^{i\omega_{n}^{H}t}e^{-iJ\theta}\phi^{H}_{n,J}(r)\right]
\end{align}
Clearly, the different normal mode spectrum suggests the vacuum defined by annihiliation of $c_{\omega^{L}_{n}}$ should be different from $|0\rangle_{SH}$, which we demanded from the dual CFT criterion. This change of vacuum should be thought of as an equivalent description of gravitational backreaction in this Dirichlet stretched horizon picture. Correspondingly, the CFT defines a local operator quenched state. We denote it as the following:
\begin{align}
    c_{\omega^{H}_{n}}|\tilde{0}\rangle_{SH} = 0; \; c_{\omega^{H}_{n}}|0\rangle_{SH} \neq 0
\end{align}
However, we will now describe how to construct microstates from massive heavy scalars in the stretched horizon background consistent with the criterion dictated by the CFT. 

\item[4.] \textbf{EXotic stretched horizon microstates:} The boundary scalar primaries contributes to the non-zero modes of one-sided Hailtonian $\hat{\mathcal{L}}^{\epsilon}_{0}$ in $\epsilon \rightarrow 0$ limit. This further suggests that the dual of those boundary primaries will have non-vanishing value at the stretched horizon in `open string' picture. By definition, this will change the boundary condition on stretched horizon. To construct such boundary modes consistently by requiring a mode expansion with normal mode spectrum $\omega_{s}$, we will have to change the stretched horizon boundary condition. Consider a mode expansion of \textit{same} $\phi_{H}$ as
\begin{align}\label{EXotic mode exp}
   \phi_{H}(r,t,\psi) = \lim_{\epsilon \rightarrow 0}\sum_{\omega_{s},J}\frac{1}{\sqrt{4\pi\omega_{s}}}\left[\tilde{c}_{\omega_{s}}e^{-i\omega_{s}t}e^{iJ\psi}\tilde{\phi}^{H}_{n,J}(r)+\tilde{c}^{\dagger}_{\omega_{n}^{H}}e^{i\omega_{s}t}e^{-iJ\psi}\tilde{\phi}^{H}_{n,J}(r)\right] 
\end{align}
However, this mode expansion will enforce us to change the stretched horizon boundary condition since, $\tilde{\phi}^{H}_{n}(r=r_{h}+\epsilon) \neq 0$. One can check that, the requirement of (\ref{EXotic mode exp}) automatically fixes the boundary condition as following:
\begin{align}\label{exotic bdy cond}
  \lim_{\epsilon \rightarrow 0} \tilde{\phi}^{H}_{n}(r=r_{h}+\epsilon) =\left[C^{H}_{1}(\omega) \left(P^{H}_{1}(\omega)e^{i\frac{\omega}{2}\log\left(\frac{r_{h}}{2\epsilon}\right)}+Q^{H}_{1}(\omega)e^{-i\frac{\omega}{2}\log\left(\frac{r_{h}}{2\epsilon}\right)}\right) \right]_{\omega=\omega_{s}-i\epsilon'}
\end{align}
Here, the appearance of $\epsilon'$ regulator in the $\epsilon \rightarrow 0$ limit is explained in appendix(\ref{A.1}). If we evaluate the RHS of the above at $\omega=\omega^{H}_{n}$, it will be zero by construction. The exact known expression for $C^{H}_{1},P^{H}_{1},Q^{H}_{1}$ are defined as follows\footnote{See the appendix(\ref{A.1}) for the details.} :
\begin{align}
   & C^{H}_{1}= \frac{r_{h}^{i(\omega+J)}e^{\frac{i\pi}{2}(1-i\omega-iJ+\nu_{H})}}{\sqrt{\log\left(\frac{r_{h}}{2\epsilon}\right)}}\left[\frac{\Gamma\left(\frac{1}{2}(1-i\omega-iJ+\nu_{H})\Gamma\left(\frac{1}{2}(1+i\omega-iJ+\nu_{H})\right)\right)\Gamma^{2}(iJ)}{\Gamma\left(\frac{1}{2}(1+i\omega+iJ+\nu_{H})\Gamma\left(\frac{1}{2}(1-i\omega+iJ+\nu_{H})\right)\right)\Gamma(i\omega)\Gamma(-i\omega)}\right]^{\frac{1}{2}}\nonumber \\
  &  P^{H}_{1}= -\frac{\pi\csc(-i\pi\omega)2^{-\frac{i\omega}{2}}e^{-\pi(\omega+J)}e^{-\frac{i\pi}{2}(1+\nu_{H})}r_{h}^{\frac{1}{2}-i(\omega+J)}\Gamma\left(\frac{1}{2}(1-i\omega+iJ+\nu_{H}) \right) }{\Gamma(iJ)\Gamma(1-i\omega)\Gamma\left(\frac{1}{2}(1+i\omega-iJ+\nu_{H}) \right)} \nonumber \\
  &  Q^{H}_{1} = \frac{\pi\csc(-i\pi\omega)2^{-\frac{i\omega}{2}}e^{-\pi(\omega+J)}e^{-\frac{i\pi}{2}(1+\nu_{H})}r_{h}^{\frac{1}{2}-i(\omega+J)}\Gamma\left(\frac{1}{2}(1+i\omega+iJ+\nu_{H}) \right) }{\Gamma(iJ)\Gamma(1+i\omega)\Gamma\left(\frac{1}{2}(1-i\omega-iJ+\nu_{H}) \right)} 
\end{align}
Clearly this type of boundary condition is generically inhomogeneous in stretched horizon background. However, by the dual construction, this belongs to the boundary Hilbert space of the thermal BCFT under modular quantization. In other words, the stretched horizon has both non-vanishing absorption and reflection profile.  The effect of such boundary condition should be reflected in two point probe correlators in such background as we will discuss later. We will denote such stretched horizon background as `EXotic stretched horizon'. However, the appearance of the same normal mode $\omega_{s}$ will define the vacuum $|0\rangle_{SH}$ as well as the microstates:
\begin{align}
    &\tilde{c}_{\omega_{s}}|0\rangle_{SH} = 0; \nonumber \\
 &   |N\rangle_{ex} = \prod_{n,J}\frac{1}{\sqrt{N_{n}!}}(\tilde{c}^{\dagger}_{\omega_{s}})^{N_{n}}|0\rangle_{SH} \sim |E\rangle^{mi}_{ex}; \; \text{with} \; \sum_{n,J}N_{n}\omega_{s}=M_{BTZ}
\end{align}
Here, we should note that we have constructed the state $|N\rangle_{ex}$ from heavy scalar with mass $\mathcal{O}(\frac{1}{\epsilon})$ which has a restricted upper mass bound with $h\epsilon<2$.  Also here the positive and negative frequency modes are normalized by satisfying Klein-Gordon(K-G) inner product in such background in leading $\epsilon \rightarrow 0$ limit. In \cite{Burman:2023kko}, it has been shown that to fix normalization from a well-defined K-G inner product, Dirichlet boundary condition as the \textit{only} admissible boundary condition, is needed in certain expansion of hypergeometric identity if we take finite $\mathcal{O}(\epsilon)$ effect into account. In other word, at finite $\epsilon$, one can not consistently construct arbitrary stretched horizon profile other than the Dirichlet one. However, in the appendix (\ref{A.1}), we argue the leading term in $\epsilon \rightarrow 0$ limit, the consistent K-G normalization is independent of the boundary condition on stretched horizon. In other words, this clearly shows how finite $\epsilon$ or finite $G_{N}$ physics is different from the physics at $G_{N} \rightarrow 0$ limit\footnote{I thank Seizi Terashima for a related discussion on this.}. 
\end{itemize}

\textit{\textbf{Comment on boundary entropy term $g_{a,b}$:}} From the previous discussion it is very clear that the EXotic stretched horizon profile as well as boundary primaries or the non-zero edge modes are strictly \textit{emergent} property of the boundary Hilbert space in $\epsilon \rightarrow 0$ limit\footnote{At finite $\epsilon$, those boundary primary states are not part of the Hilbert space(spanned by eigenstates of the $\hat{\mathcal{L}_{0}^{\epsilon}}$) of modular quantization, which is consistent with the observation on finite $\epsilon$ admissibility of Dirichlet stretched horizon.}, which is expected to capture the non-perturbative effect or the breakdown of EFT in gravity description. The effect of such states is explicitly understood from the non-vanishing boundary entropy term $g_{a,b}$ in the `closed string' channel. More explicitly from \cite{Das:2026npy}, 
\begin{align}
    g_{a}=\lim_{\epsilon \rightarrow 0}\log( \langle a|0\rangle)   = \log c_{0}, \; \text{where} \lim_{\epsilon \rightarrow 0}|a\rangle=\lim_{\epsilon \rightarrow 0}\sum_{h}c_{h}|h\rangle\rangle\approx\sum_{h}c_{h}|h\rangle
\end{align}
Since those states are normalizable in the shrinking limit and form a Hilbert space $\mathcal{H}_{int}$, $\sum_{h}c_{h}=1$. Hence $\log c_{0}$ must be negative\footnote{I thank Mir Afrasiar for a related discussion on this.}. However, apriori it is not clear whether it is $\mathcal{O}(1)$ or $\mathcal{O}(\frac{1}{G_{N}})$. We will now argue that this term is vanishingly small or $\mathcal{O}(\epsilon)$. To argue this, we will first discuss the following observations:
\begin{itemize}
    \item We have argued that most of the microstates constructed out of Virasoro as well as low lying bulk primaries in `open string' channel correspond to Vacuum ishibashi state $|0\rangle\rangle$ in `closed string' channel\footnote{Clearly, this corresponds to a many to one map. However, we have claimed in \cite{Das:2026npy} that there exists an isomorphism between $\mathcal{H}_{edge}$ and $\mathcal{H}_{int}$ in $\epsilon \rightarrow 0$ limit. This excludes the vacuum sector. The large gap in the $\mathcal{H}_{int}$ should be understood as a large spectrum of zero mode primaries in $\mathcal{H}_{edge}$. Thus there indeed exists an one to one correspondence for boundary \textit{primaries} between those two emergent Hilbert spaces corresponding to two different descriptions. However, this emergent Hilbert spaces are explicitly related to the breakdown of EFT.}. The existence of boundary primaries in the microcanonical silver of $\Delta_{\epsilon}\sim M_{BTZ}$ should be of $\mathcal{O}(1)$. This reflects only $\mathcal{O}(1)$ number of bcc heavy primaries $h\sim \mathcal{O}(c)$ in the `closed string' channel\footnote{We have only the single-trace bcc primaries in the absence of descendants in the shrinking limit\cite{Das:2026npy}. Correspondingly, the modular Viraasoro descendants $\hat{\mathcal{L}}_{-n}$ would not be defined in the $\epsilon \rightarrow 0$ limit.}.


    \item As we mentioned, at finite $\epsilon$ only Dirichlet boundary condition at stretched horizon is admissible. Hence, to see the $\mathcal{O}(\epsilon)$ effect of two point correlators of probe fields, we could directly work in Dirichlet stretched horizon background as in \cite{Das:2026npy}. There, it is argued that the first finite $\epsilon$ correction effect is an oscillatory in time behavior.
    \begin{align}
     \lim_{r\rightarrow\infty,\epsilon\rightarrow0}   \langle E|\mathcal{O}_{L}(t)\mathcal{O}_{L}(0)|E\rangle = \langle\mathcal{O}_{L}(t)\mathcal{O}_{L}(0)\rangle_{HHI} + e^{-\frac{S_{BH}}{2}}f(e^{it})
    \end{align}
    Here $f$ is a smooth function capturing erratic or oscillatory behavior in $t$. This is precisely the \textit{finite} $\mathcal{O}(\epsilon)$ effect as we reviewed in appendix (\ref{A.1}). In \cite{Burman:2023kko}, the exponential suppression has been argued by the effect of variance if one consider a typical state within the microcanonical energy silver $E\sim (M_{BTZ},M_{BTZ}+\delta M)$. However, to define such state, one need to assign a state average with a `typical' measure. Here, instead of doing any state average, we can argue the exponential suppression purely from the \textit{finite} and $\mathcal{O}(\epsilon)$ effect of a single microstate correlator within the same energy silver. The variance will also be suppressed in the continuum limit\footnote{In this limit, the discrete sum can be converted into integral which was crucial to obtain the finite HHI correlator as noticed in \cite{Burman:2023kko} and further emphasized in \cite{Das:2026npy}.}, but with the $\mathcal{O}\left(\frac{1}{\log\left(\frac{r_{h}}{2\epsilon}\right)}\right)\sim \mathcal{O}(G_{N})$\footnote{I would like to thank Vaibhab Burman regarding this discussion in \cite{Burman:2023kko}.} for such a two point probe in a single pure microstate. However, one can check that the functional form of the variance is still exponentially decaying in the $\epsilon \rightarrow 0$ limit. Interestingly, a non-zero variance for such two point correlator might indicate an emergence of local scalar interaction for bulk probe scalar operators. 
    In other words, the unitarity resolution in such setting is purely due to a non-perturbative effect or \textit{finite} $\mathcal{O}(\epsilon)$ effect encoded within the single microstate two point correlator, as we claimed in \cite{Das:2026npy}. 

    \item In \cite{Das:2026npy}, we have shown that HHLL vacuum block dominance in the `closed string' channel would give oscillatory behavior at $c \rightarrow \infty$ limit under modular quantization. This is argued to be crucial in restoring unitarity as well as a signature for breakdown of EFT. 

    \item Considering $|a\rangle\rangle=|b\rangle\rangle$,`Open closed string duality suggests\footnote{The correct version should be the equivalence between thermal correlator and dual boundary state correlator. However, in \cite{Das:2026npy}, we have argued that thermal correlator is also reproduced by single microstate correlator. By the virtue of only admissible Dirichlet boundary condition at finite $\epsilon$, we can explicitly compute any probe correlator at finite $\epsilon$ with Dirichlet stretched horizon background and taking $\epsilon \rightarrow 0$ limit.}:
    \begin{align}
     \lim_{r\rightarrow\infty,\epsilon\rightarrow0}   \langle E|\mathcal{O}_{L}(t)\mathcal{O}_{L}(0)|E\rangle \sim  |c_{0}|^{2}\langle 0|\mathcal{O}_{L}(t)\mathcal{O}_{L}(0)|0\rangle+   \sum_{H}|c_{H}|^{2}\langle \mathcal{O}_{H}|\mathcal{O}_{L}(t)\mathcal{O}_{L}(0)|\mathcal{O}_{H}\rangle 
    \end{align}
\end{itemize}
The cubic interactions are absent in the the $\epsilon \rightarrow 0$ or dual $c\rightarrow \infty$ limit and consistently provides a GFF limit in the dual BTZ description. As we will argue later, the four-point HHLL function will have non-trivial non-vanishing outcome in the same limit due to the effect of change in boundary condition of stretched horizon. 

From these observations made above, we can readily argue that 
\begin{align}
  |c_{h}|^{2} = e^{-S_{BH}/2} \text{or} \; \mathcal{O}(\epsilon); \;  \text{and}  \; N_{h}\sim \mathcal{O}(1)
\end{align}
where $N_{h}$ denotes the number of bcc primaries in the shrinking limit of `closed string' channel above the large gap. This would further gives:
\begin{align}
    |c|_{0} \sim 1-\mathcal{O}(\sqrt{\epsilon}), \; S_{bdy} \sim -\mathcal{O}(\epsilon)
\end{align}
Hence the effect of boundary entropy is vanishingly small and can be ignored in the exact semiclassical limit.

\textbf{\textit{Interpretation of bcc primaries and finite $\epsilon$ effect:}}
From the above discussion, we have seen the shrinking limit of the holographic `closed string' channel $\mathcal{H}_{int}$ is `one dimensional' or \textit{more correctly} $\mathcal{O}(1)$ dimensional. Hence, to probe the `non trivial' $\mathcal{H}_{int}$, one should consider the $\mathcal{O}(\epsilon)$ effect in the `open string' channel. 
However, being a superposition of state $|\psi\rangle=\sum_{h}c_{h}|h\rangle$, one might wonder on how to interpret it in any kind of bulk description which necessarily involves non-perturbative correction. To be more precise, we get
\begin{align}\label{corr}
  \langle \mathcal{O}(t)\mathcal{O}(0)\rangle_{\beta} \approx \langle E|\mathcal{O}(t)\mathcal{O}(0)|E\rangle \approx \langle\mathcal{O}(t)\mathcal{O}(0)\rangle_{HHI}+e^{-\frac{S_{BH}}{2}}f(e^{it})\approx \langle\psi|\mathcal{O}(t)\mathcal{O}(0)|\psi\rangle.
\end{align}
Here $|\psi\rangle\approx|0\rangle+\mathcal{O}(1)e^{-\frac{S_{BH}}{4}}|h\rangle$. We have seen that the finite $\epsilon$ effect has clear relation to finite entropy or finite area of black hole. On the other hand, it accompanies an $-\mathcal{O}(\epsilon)$ boundary entropy. Hence, in the strict $\epsilon \rightarrow 0$ or in the strict semiclassical limit, the effect of superposition is absolutely not visible upto Page time\footnote{This might have some connection to the discussion on decoherence in the presence of killing horizon \cite{Danielson:2022tdw}, \cite{Danielson:2022sga}. However, see also \cite{Biggs:2024dgp}.}. In the literature, a related type of macroscopic superposition of backgrounds have been discussed \cite{Hsu:2013cw}-\cite{Calmet:2024tyu}, in the context of post Page unitarity.  Let us comment three possibilities on the interpretation in `closed string' channel:
\begin{itemize}
    \item The most straightforward possibility is that at finite $\epsilon$, $|\psi\rangle$ has no semiclassical gravity interpretation. The only sensible meaning comes from the Dirichlet stretched horizon at finite $\epsilon$ in this picture. However, this does not explain the finite entropy or the appearance of $\mathcal{H}_{int}$ or $\mathcal{H}_{edge}$.
    \item The second possibility is the rightmost side of the equation (\ref{corr}) is simply wrong. This might be possible, once we try to interpret the gravity Hilbert space in terms of direct sum of superselection sectors or boundary conditions. Here, one may interpret in $\epsilon \rightarrow 0$ limit: 
    \begin{align}\label{gravity Hil}
        \mathcal{H}_{grav} = \bigoplus_{i\in \{\mathcal{H}_{edge},\;|0\rangle\}}\mathcal{H}_{i}
    \end{align}
     This is simply because the elements of $\mathcal{H}_{edge}$ are  zero modes of total modular Hamiltonian, which generates the time for asymptotic observer and can be identified with ADM clock as we argued in \cite{Das:2026npy}. Note that, the isomorphism with $\mathcal{H}_{int}$ as part of `closed string' channel\footnote{This isomorphism is also natural from the identification of fixed point primaries being the zero eigenmodes of total modular Hamiltonian \cite{Das:2024mlx}.} also manifests this as the gravitational Hilbert space. We claimed in \cite{Das:2026npy} that it may have direct interpretation in terms of `fixed area states' \cite{Dong:2018seb},\cite{Dong:2022ilf}. Also in our description, this is related to both compact objects with Dirichlet and EXotic stretched horizon\footnote{EXotic stretched horizon profiles could be naturally visualized by `fixed area states' in gravitational path integral description, where we have fixed the boundary condition given by the mass and normal modes of corresponding heavy scalar.}. For such an interpretation, if we use the channel duality for a fixed superselection sector, the entropy contribution comes only from vacuum Ishibashi sector\footnote{Contribution from other sectors will be exactly vanishing as one take the shrinking limit in the `closed string' channel.}, having no boundary entropy term. Hence, just from this interpretation, we do not find a sensible meaning of \textit{emergence} of the edge mode sector. Similarly, being the emergent part in $\epsilon \rightarrow 0$ limit, we do not have a clear finite $\epsilon$ meaning from this interpretation. However, we can still interpret
     \begin{align}\label{reint edge}
         \langle\mathcal{O}(t)\mathcal{O}(0)\rangle_{HHI}+e^{-\frac{S_{BH}}{2}}f(e^{it}) \approx \lim_{\epsilon\rightarrow 0}\langle E|\mathcal{O}(t)\mathcal{O}(0)|E\rangle+\mathcal{O}(\epsilon)\; _{ex}\langle E| \mathcal{O}(t)\mathcal{O}(0)|E\rangle_{ex}
     \end{align}
     We expect that this description of (\ref{gravity Hil}) is still universally valid for gravity in the presence of horizon, since modular quantization also includes near horizon CFTs for non-extremal black holes in higher dimensions. The sole point of this possibility is to not give an independent interpretation for the dual `closed string' channel or $\mathcal{H}_{int}$.
     \item The third possibility is to reinterpret (\ref{corr}) in a dynamical sense. In other words, we may think of the evolution of the single-sided BTZ black hole or two-sided AdS-Rindler in which, upto Page time, the vacuum $|0\rangle$ is dominated, whereas after it, there will be a breakdown in EFT. In other words, Unitarity is restored due to the dominance of such bcc primaries $|h\rangle$ over the vacuum after Page time. This is also guaranteed if we use the channel duality, where it is argued that at Page time, there must be a breakdown from the null trajectory of massless scalar. Even though, this is specific to BTZ, this picture may lead us to understand evolution of blackhole interior\footnote{For other higher dimensional non-extremal black holes, one may further need to understand the geometric meaning of `closed string' vacuum states. Here, in this special case, the asymptotic large diffeomorphism or the boundary gravitons are enough to geometrize the states.}. In particular, one main goal is to study the single sided(with one exterior) BTZ evolution which has meaningful finite entropy effect. However, we must note that, such reinterpretation demands a directionality of time. In other words, we would like to study whether $|0\rangle \rightarrow |h\rangle$ has any dynamical or out-of-equilibrium analogue. 
\end{itemize}
Hence, to interpret the breakdown of EFT after Page time, the real question being is how to make a sensible picture of the change in vacuum dominance. If we rethink such a breakdown is purely dynamical, we may still hope to capture the related bulk effect or exactly where the breakdown happens. Interestingly, the effect of finite $G_{N}$ or finite $\epsilon$ is encoded in the coefficient $c_{h}$ for such state in the `closed string' channel. Hence we may still hope that the breakdown could have a geometric understanding. Unfortunately, the semiclassical bulk description of bcc primaries $|h\rangle$ above BTZ threshold $h>\frac{c}{24}$ has been constructed in \cite{Das:2024mlx} in modular quantization, purely from boundary graviton contribution. More precisely, using the boundary diffeomorphism with the non-vanishing stress tensor profile in those states, the Banados geometry reduces to horizonless conical defect geometry in AdS$_{3}$ as we will review in appendix (\ref{B}). 
We expect there will be some breakdown in this geometric description while treating it as a change of vacuum dominance after Page time and incorporating the finite (yet small) boundary entropy term. We will return to it in the last section of this note. Since such state is exactly isomorphic to edge state constitueting the atypical microstate or scars from modular quantization, we call a geometric description of the same as \textit{microstate geometry}.

\textit{\textbf{Connection to dynamical phase transition of Floquet CFT:}} The dual conical defect geometry corresponding to bcc primary of weight $h=\frac{c}{24}\frac{\Lambda^{2}d}{\pi^{2}}$, which sets the microcanonical energy $E=M_{BTZ}$, has the following metric as we reviewed in the appendix (\ref{B})\footnote{The metric correspond to $\alpha=1$ in (\ref{conical def}).} :
\begin{align}\label{bcc dual}
    ds^{2}_{bcc} = -(r^{2}+\frac{\Lambda^{2}d}{\pi^{2}})dt^{2}+\frac{dr^{2}}{r^{2}+\frac{\Lambda^{2}d}{\pi^{2}}}+r^{2}d\theta^{2}
\end{align}
On the other hand, the vacuum $|0\rangle$ is holographically geometrized as the large BTZ upon compactifying the $\theta$ coordinate in the suitable limit\footnote{Or, by using image sum of both side of AdS-Rindler boundary coordinate \cite{Das:2026npy}.} \cite{}
\begin{align}
    ds^{2}_{vac} = -(r^{2}-\frac{\Lambda^{2}d}{\pi^{2}})dt^{2}+\frac{dr^{2}}{r^{2}-\frac{\Lambda^{2}d}{\pi^{2}}}+r^{2}d\theta^{2}
\end{align}
These two geometries are related to each other by wick-rotation of $(r,t,\theta)\rightarrow(ir,it,i\theta)$. In \cite{Das:2024vqe}, the dual of SL(2,$\mathbb{C}$) invariant conformal vacuum described by a Hamiltonian of so-called `non heating phase', has exactly the same geometric structure of \ref{bcc dual}. The corresponding SL(2,$\mathbb{R}$)-deformed Hamiltonian is 
\begin{align}\label{non heating floquet}
    H_{nh}=\alpha' (L_{0}+\bar{L}_{0})+\beta'(L_{1}+L_{-1}+\bar{L}_{1}+\bar{L}_{-1}); \; \alpha'>\beta', \; \frac{\Lambda\sqrt{d}}{\pi}=\sqrt{\alpha'^{2}-4\beta'^{2}}.
\end{align}
The $\alpha',\beta'$ is suitably chosen as in modular quantization. The same conformal vacuum has been geometrized to BTZ while considering the following heating phase Hamiltonian or the CFT modular Hamiltonian on a circle
\begin{align}\label{fine tuned Floquet}
    H_{h} = \alpha (L_{0}+\bar{L}_{0})+\beta(L_{1}+L_{-1}+\bar{L}_{1}+\bar{L}_{-1}); \; \frac{\Lambda\sqrt{d}}{\pi}=\sqrt{4\beta^{2}-\alpha^{2}}
\end{align}
Here, the $H_{h}$ is the \textit{fine tuned modular Hamiltonian}. On the other hand, the special choice $\alpha=0,\beta=\frac{\Lambda\sqrt{d}}{2\pi}=\frac{1}{2\pi}\log\left(\frac{2}{\epsilon}\right)$ reduces to the special choice $H_{sp}$ we described previously. In \cite{Das:2024vqe}, it has been noticed that the non-heating phase Hamiltonian is unitarily equivalent\footnote{Even though, CFT is primarily defined on Euclidean manifold, the Lorentzian Unitarity is manifested through the definition of Hermiticity. See \cite{Ishibashi:2016bey} for a nice review.} to radial quantization and has exactly the opposite structure of quantization contour of modular quantization. In other words, the Euclidean space-time contour is wick-rotated with respect to the other. The bulk representation is also capturing the same in bulk ($r,t$) plane as we will briefly discuss in the next section. 

In the Floquet CFT or periodically driven CFT framework \cite{Wen:2018agb}-\cite{Porey:2026wgb}, the transition from heating ($H_{h}$) to non-heating ($H_{nh}$) phase describes a dynamical phase transition subjected to drive protocol which we briefly review in next section. Interestingly, if we take the CFT to be $c=\mathcal{O}(1)$, the transition time is set by the assigned Page time $\mathcal{O}(S_{BH})$. We will see at the end section, that this type of phase transition has a direct geometric meaning in terms of a closed `baby' Universe in dS upon analytic continuation by considering a \textit{single sided BTZ with dS core}. To summarize, the goal is to reinterpret $\mathcal{H}_{int}$ as the following:

\textit{Change in vacuum dominance $|0\rangle \rightarrow|h\rangle$ within `closed string' channel of modular quantization after `Page time' $\implies$ dynamical phase transition by a change of Floquet Hamiltonian $H_{h}\rightarrow H_{nh}$ acting on same reference conformal vacuum $|0\rangle$.}

\subsection{Microstate correlators and gravitational correction}\label{sec1.3}
Here we will discuss lower point correlators from the stretched horizon or `open string' dual picture in one-sided AdS$_{3}$ Rindler. 

\textit{\textbf{One-point correlators:}}
There are following possible one point correlators: $\langle E|\mathcal{O}|E\rangle$ and cross correlators $\langle E|\mathcal{O}|E'\rangle$. Since the bulk description is made out of free scalars, all of the one point probe scalar correlators will be vanishing. This is also consistent with the $c=\mathcal{O}(1)$ free bosonic CFT in $\epsilon \rightarrow 0$ limit by utilizing `open closed string' duality and vacuum dominance in `closed string' channel. Intrinsically, this is related to the fact that at $\epsilon \rightarrow 0$ limit, the effect of boundary condition can be ignored\footnote{However at finite $\epsilon$, it could be non-zero and depends on the value of zero mode of the corresponding primary vertex operator. See for instance equation (2.69) of \cite{Das:2026npy}, which computes `open string' vacuum($|0\rangle_{\epsilon}$) one point correlator at finite $\epsilon$ and it behaves like BCFT one point bulk correlator. We expect this correction in a BCFT microstate could be captured from higher moments in stretched horizon one-point correlator. For instance, the non-zero variance for such one point probe(should be $\mathcal{O}(1)$ in the continuum limit) might capture two-point correlation.} for any bulk primary of the BCFT as argued in \cite{Das:2026npy}. On the other hand, the dual `holographic closed string' channel also shows the factorization or GFF limit of the holographic CFT in exact $c \rightarrow \infty$ limit. 
Hence, from such one-point bulk probe correlators, we could not see the effect of non-trivial stretched horizon boundary condition in exact $\epsilon \rightarrow 0$ limit.

\textit{\textbf{Two point correlators and comments on HHLL:}}
For light probes, two point correlators will reduce to HHI correlators (in exact $\epsilon \rightarrow 0$ limit) for all the microstates except $|N\rangle_{ex}$\footnote{We have shown that for massless scalars in \cite{Burman:2023kko},\cite{Das:2026npy}. For other probe massive scalars, this is also true as one can check in a straightforward way as we mentioned earlier. The crucial input is the unaffected normal mode spectrum.}. Naively, it seems that a correlator of the form $_{ex}\langle N|\phi_{L}\phi_{L}|N\rangle_{ex}$ should also factorize to $\langle \phi_{L}\phi_{L}\rangle_{HHI}$ in $\epsilon \rightarrow 0$ limit due to the absence of interaction. However, as we will argue, the non-trivial stretched horizon profile of $|N\rangle_{ex}$ would change the correlators from a naive HHI correlator. The point we want to stress is that the state $|N\rangle_{ex}$ creates a \textit{non-trivial background}, where one should compute the probe scalar correlators. To make it more precise, let us consider the mode expansion of $\phi_{L}$ as in (\ref{light probe})
\begin{align}
  \phi_{L}(r,t,\theta) = \sum_{n,J}\frac{1}{\sqrt{4\pi\omega_{n}^{L}}}\left[b_{\omega_{n}^{L}}e^{-i\omega_{n}^{L}t}e^{iJ\theta}\phi^{L}_{n}(r)+b^{\dagger}_{\omega_{n}^{L}}e^{i\omega_{n}^{L}t}e^{-iJ\theta}\phi^{L}_{n}(r)\right]
\end{align}
The crucial point is that this probe scalars should satisfy the boundary condition set by (\ref{exotic bdy cond}). This in turn will change the $\omega_{n}$ to a new $\omega_{new}$. In more details,
\begin{align}\label{HHLL bdy cond}
   \lim_{\epsilon \rightarrow 0} \tilde{\phi}^{L}_{n}(r=r_{h}+\epsilon) &=\left[C^{L}_{1}(\omega) \left(P^{L}_{1}(\omega)e^{i\frac{\omega}{2}\log\left(\frac{r_{h}}{2\epsilon}\right)}+Q^{L}_{1}(\omega)e^{-i\frac{\omega}{2}\log\left(\frac{r_{h}}{2\epsilon}\right)}\right) \right]_{\omega=\omega_{new}} \nonumber \\
  &  = \left[C^{H}_{1}(\omega) \left(P^{H}_{1}(\omega)e^{i\frac{\omega}{2}\log\left(\frac{r_{h}}{2\epsilon}\right)}+Q^{H}_{1}(\omega)e^{-i\frac{\omega}{2}\log\left(\frac{r_{h}}{2\epsilon}\right)}\right) \right]_{\omega=\omega_{s}-i\epsilon'} 
\end{align}

Here $C_{1}^{L},P^{L}_{1}$ and $Q^{L}_{1}$ have the following expressions:
\begin{align}
     & C^{L}_{1}= \frac{r_{h}^{i(\omega+J)}e^{\frac{i\pi}{2}(1-i\omega-iJ+\nu_{L})}}{\sqrt{\log\left(\frac{r_{h}}{2\epsilon}\right)}}\left[\frac{\Gamma\left(\frac{1}{2}(1-i\omega-iJ+\nu_{L})\Gamma\left(\frac{1}{2}(1+i\omega-iJ+\nu_{H})\right)\right)\Gamma^{2}(iJ)}{\Gamma\left(\frac{1}{2}(1+i\omega+iJ+\nu_{L})\Gamma\left(\frac{1}{2}(1-i\omega+iJ+\nu_{L})\right)\right)\Gamma(i\omega)\Gamma(-i\omega)}\right]^{\frac{1}{2}}\nonumber \\
  &  P^{L}_{1}= -\frac{\pi\csc(-i\pi\omega)2^{-\frac{i\omega}{2}}e^{-\pi(\omega+J)}e^{-\frac{i\pi}{2}(1+\nu_{L})}r_{h}^{\frac{1}{2}-i(\omega+J)}\Gamma\left(\frac{1}{2}(1-i\omega+iJ+\nu_{L}) \right) }{\Gamma(iJ)\Gamma(1-i\omega)\Gamma\left(\frac{1}{2}(1+i\omega-iJ+\nu_{L}) \right)} \nonumber \\
  &  Q^{L}_{1} = \frac{\pi\csc(-i\pi\omega)2^{-\frac{i\omega}{2}}e^{-\pi(\omega+J)}e^{-\frac{i\pi}{2}(1+\nu_{L})}r_{h}^{\frac{1}{2}-i(\omega+J)}\Gamma\left(\frac{1}{2}(1+i\omega+iJ+\nu_{L}) \right) }{\Gamma(iJ)\Gamma(1+i\omega)\Gamma\left(\frac{1}{2}(1-i\omega-iJ+\nu_{L}) \right)} 
\end{align}
From this equation, one can in principle obtain $\omega_{new}$ in terms of $\omega_{s}$. However, without explicitly solving such complicated equation, we can clearly see that the relation is not linear\footnote{One can not find a relation of $\omega_{new}$ by a simple shift of $\omega_{s}$.}. We note that, the linear in $n$ dependence of $\omega_{s}$ was crucial to reproduce the HHI correlator in the $\epsilon \rightarrow 0$ limit. Hence the two point correlator in $|N\rangle_{ex}$ reduces to the following:
\begin{align}
&   _{ex}\langle N|\phi_{L}\phi_{L}|N\rangle_{ex} = \langle \tilde{N}|\tilde{\phi}_{L}\tilde{\phi}_{L}|\tilde{N}\rangle, \; \text{where} \; 
   |\tilde{N}\rangle = \prod_{n}\frac{1}{\sqrt{\tilde{N}_{n}}}(\tilde{b}^{\dagger}_{\omega_{new}})^{\tilde{N}_{n}}|0\rangle_{new} \nonumber \\
& \text{and} \; \tilde{\phi}_{L}(r,t,\psi)= \sum_{n}\frac{1}{\sqrt{4\pi\omega_{new}}}\left[\tilde{b}_{\omega_{new}}e^{-i\omega_{new}t}e^{iJ\psi}\tilde{\phi}^{L}_{n}(r)+\tilde{b}^{\dagger}_{\omega_{new}}e^{i\omega_{new}t}e^{-iJ\psi}\tilde{\phi}^{L}_{n}(r)\right] , \; \tilde{b}_{\omega_{new}}|0\rangle_{new} = 0
\end{align}
Computing such correlators directly from the stretched horizon background certainly needs numerical analysis. However, our main purpose is to argue that such correlators should not reproduce standard HHI correlator. Using `open closed string' duality or the isomorphism between two emergent Hilbert spaces, we may say that this is similar to the $\langle H|LL|H\rangle$ correlator\footnote{The exact large $c$ vacuum block dominance need not be reproduced from such correlators. This is expected since the appearance of such state is related to the EFT breakdown which captures finite $\epsilon$ effect.}, which has oscillatory behavior above the BTZ threshold under modular quantization \cite{Das:2026npy}. We expect this is due to $\omega_{new}$, which do not have linear in $n$ dependence and should not have a smooth continuum limit like $\omega_{s}$ to stop the thermal decay. As we will discuss in appendix(\ref{A.1}) , to get a finite $\epsilon$ effect, the discreteness of normal modes persists even in Dirichlet stretched horizon background. The equation (\ref{HHLL bdy cond}) as well as equation (\ref{reint edge}) explicitly suggests that this might be the case. Interestingly, in \cite{Das:2023xge}, four-point amplitude involving highly excited string state(H) and tachyon(T) shows typicality as well as chaotic behavior for bosonic strings. This HTTH behavior is reminiscent to HHLL block in radial quantization which reproduces thermality above BTZ threshold. It would be interesting to see whether the erratic fluctuation from such $\omega_{new}$ may still indicate chaotic behavior in the spectrum in the context of modular quantization, which needs a further careful study.

\section{Floquet CFT and observer in a closed universe}\label{sec2}
 \subsection{Floquet CFT and observer(s)}\label{sec2.1}
 The most surprising feature of Floquet CFT describing an out-of-equilibrium dynamics \cite{Wen:2018agb}-\cite{Porey:2026wgb}, is an exact mapping of a time dependent system to a time independent Floquet Hamiltonian in Floquet stroboscopic time. The another surprising feature is the generic breaking of time reversal symmetry of the time independent Floquet Hamiltonian even being a microscopic theory. For instance, in the simplest model, one can consider a two-step drive protocol, in which a CFT on a circle is evolved with a Hamiltonian $H_{1}$ for a time interval $T_{1}$, followed by another Hamiltonian $H_{2}$ for a time interval $T_{2}$. In principle, $H_{1,2}$ may have time-reversal symmetry. This defines an inherently time-dependent system under $n$ number of drive. In particular to CFT, the drive is defined in Euclidean time $T_{1,2}$.

\begin{align}\label{Floquet}
    \underbrace{ e^{-H_{1}T_{1}}e^{iH_{2}T_{2}}e^{-H_{1}T_{1}}e^{-H_{2}T_{2}}\dots e^{-H_{1}T_{1}}e^{-H_{2}T_{2}}}_{\text{n times}} = e^{-H_{F}(T_{1},T_{2})t}
\end{align}
Here $H_{F}$ is the \textit{time independent}(not a function of $n$) Floquet Hamiltonian and generates time translation symmetry in a stroboscopic time $t=n(T_{1}+T_{2})\equiv nT$. However, this symmetry is \textit{only} preserved when it acts on a quantum state which preserves the symmetry\footnote{For example, the SL(2,$\mathbb{C})$ invariant conformal vacuum will preserve this for the current example, where $H_{F}$ is generated by linear combination of global Virasoro generators.}. By treating $T_{1,2}$ infinitesimally small, one may also make the time parameter $t$ continuous. To get the Lorentzian description, one need to do the analytic continuation of stroboscopic time $t \rightarrow it$. However, one can simply see that, \textit{generically} by changing $t\rightarrow-t$ or $(T_{1,2}\rightarrow-T_{1,2})$\footnote{Of course, changing $n\rightarrow-n$ does not make sense physically.}, $H_{F}(-T_{1},-T_{2})\neq H_{F}(T_{1},T_{2})$. Hence, generically time reversal symmetry is broken under such periodic drive.

In our context, we can simply choose a three step periodic drive protocol on a circle using which we can construct $H_{h}$. To do that, we choose $H_{1}=-L_{-1}, H_{2}=-L_{0}, H_{3}=-L_{1}$\footnote{We have omitted the anti holomorphic part for the simplicity.}  for the time interval $T_{1},T_{2}$ and $T_{3}$ respectively. We note that, $H_{1},H_{2},H_{3}$ individually has time reversal symmetry\footnote{Here, $H_{2}$ is the Hamiltonian corresponding to radial quantization.}. Following the appendix (A) of \cite{Das:2024vqe} \footnote{See also the references therein.}, we can rewrite the effective Hamiltonian for one period drive:
\begin{align}
    e^{-T_{1}(-L_{-1})}e^{-T_{2}(-L_{0})}e^{-T_{3}(-L_{1})} = e^{\alpha L_{0}+\beta(L_{1}+L_{-1})}
\end{align}
Here,
\begin{align}
    T_{1}=T_{3}=\frac{\frac{2\beta\pi}{\Lambda\sqrt{d}}\sin\frac{\Lambda\sqrt{d}}{2\pi}}{\cos\frac{\Lambda\sqrt{d}}{2\pi}-\frac{\alpha\pi}{\Lambda\sqrt{d}}\sin\frac{\Lambda\sqrt{d}}{2\pi}}, \; T_{2}=e^{\frac{1}{\left(\cos\frac{\Lambda\sqrt{d}}{2\pi}-\frac{\alpha\pi}{\Lambda\sqrt{d}}\sin\frac{\Lambda\sqrt{d}}{2\pi}\right)^{2}}}
\end{align}
This provides a simpler realization, where we can construct the fine tuned (total) modular Hamiltonian of a CFT on subregion of a circle, where $\alpha,\beta$ are generically a function of $T_{1,2,3}$. Again, we must mention that this is \textit{not} an unique way to construct the same Hamiltonian. One can use different drive protocol including quasi-periodic, higher step periodic as well as random drive to make such fine-tuned modular Hamiltonian. The key point we want to emphasize is that, here we discuss the possibility of a different origin of the $H_{mod}$, which has no direct connection to subregion entanglement or density matrix. On the other hand, to create the \textit{special} modular Hamiltonian with $\alpha=0$ and $\beta=\log\left(\frac{2}{\epsilon}\right)$, we can not assign such a simple drive protocol. In other words, to make such a $T_{1,2}$ independent Floquet Hamiltonian, one may construct some kind of random drive protocol. For instance, one may ask whether the following could be possible:
\begin{align}
    \int d\alpha d\beta e^{-T_{1}H^{\alpha}_{1}}e^{-T_{2}H_{2}^{\beta}}P(\alpha,\beta) \overset{?}{=} e^{-H_{sp}(T_{1}+T_{2})}
\end{align}
Here $P$ should be a probability measure for random variable $(\alpha,\beta)$. Here $\alpha,\beta$ could be thought of as some function of drive amplitude. See also related and other discussion on randomly driven CFT in \cite{Wen:2020wee}, \cite{Wen:2021mlv}. This would be an interesting direction to see whether such a construction possible. However, we should emphasize that doing such random drive \textit{does not} make the underlying CFT to be random. Here, $H^{\alpha,\beta}_{1,2}$ are still made out of $SL(2,\mathbb{R})$ generators and one can take the same underlying CFT. This is \textit{special}, since it has time reversal symmetry $\textit{T}$ as well as the spatial reflection symmetry \textit{R}. \textit{R} symmetry could be understood from the quantization curve of such $H_{sp}$, for which the fixed points are mapped to the imaginary axis $z_{f}=\pm i$ on the complex plane, which has reflection symmetric structure for spatial points on both side. Hence this type of modular flow respects the \textit{CRT} symmetry of the conformal vacuum\footnote{Which lies in the shrinking limit of `closed string' channel. We should note that the `closed string' Hamiltonian $\Lambda\sqrt{d}(L_{0}+\bar{L}_{0})$ does \textit{not} break the time reversal symmetry even for a fine tuned or generic case. This is simply because the time reversal in the `closed string' channel has no relation to the time reversal in `open string' channel due to independent definition of times.}, which is associated to the type-III$_{1}$ algebra\footnote{It is well-known that Tomita-Takeshaki modular theory is purely constructed for type-III algebra, where one construct modular operator and modular conjugation \textit{J} which makes the reference cyclic and separating vacuum invariant \cite{Witten:2018zxz}-\cite{Liu:2025krl}. In particular, for 2d CFT the reference vacuum is the conformal vacuum and \textit{J}=\textit{CRT}.}. In the context of fine tuned modular Hamiltonian, \textit{T} breaking is purely a consequence of the drive. This picture is reminiscent to Susskind's proposal, that in dS, $CRT$ must be a spontaneously broken gauge symmetry \cite{Susskind:2025wyn}-\cite{Susskind:2026moe}\footnote{I thank the organizers of ``Relativity Reframed: Quantum Reference Frames and Gravity"(2026), where a talk on this has been presented by Susskind.}. Defining(or quantizing) the underlying CFT in the \textit{Floquet reference frame} provides an alternative underlying mechanism for that\footnote{See also related discussion on global symmetry as well as time reversal symmetry in the context of holography and quantum gravity \cite{Harlow:2018jwu}-\cite{Harlow:2023hjb}.}.

So far, the previous discussion is true for fixed time periods or drive frequencies $T_{1,2}$. The another surprising part of Floquet CFT will occur if one vary $T_{1,2}$. For instance, if we change $T_{1,2}\rightarrow T'_{1,2}$, the Floquet Hamiltonian will change consequently $H_{F}(T_{1},T_{2})\rightarrow H'_{F}(T'_{1},T'_{2})$. Apparently, this makes the Floquet Hamiltonian to be time dependent. However, note that, due to such change in periods, the stroboscopic time will also change as $t(=nT)\rightarrow t'(=nT')$, where $T'=(T'_{1}+T'_{2})$. Hence at every instant of changing drive frequency, there exists a \textit{new} stroboscopic time, in which the Floquet Hamiltonian becomes time independent. Surprisingly, by such procedure of changing drive frequency(as well as drive amplitude), one would end up with \textit{different dynamical phases}. For instance, in the context of SL(2,$\mathbb{R}$) as well as SL$^{(q)}$(2,$\mathbb{R}$) drive protocol, there indeed exists two different phases: heating and non-heating, separated by a phase boundary. See \cite{Wen:2018agb}-\cite{Porey:2026wgb} for extensive study on such dynamical phase transition including higher dimensions. In our context, to make a transition from $H_{h}\rightarrow H_{nh}$, one can similarly change $T_{1,2,3}\rightarrow T'_{1,2,3}$, where
\begin{align}
    T'_{1}=T'_{3}=\frac{\frac{2\beta'\pi}{\Lambda\sqrt{d}}\sinh\frac{\Lambda\sqrt{d}}{2\pi}}{\cosh\frac{\Lambda\sqrt{d}}{2\pi}-\frac{\alpha'\pi}{\Lambda\sqrt{d}}\sinh\frac{\Lambda\sqrt{d}}{2\pi}}, \; T'_{2}=e^{\frac{1}{\left(\cosh\frac{\Lambda\sqrt{d}}{2\pi}-\frac{\alpha'\pi}{\Lambda\sqrt{d}}\sinh\frac{\Lambda\sqrt{d}}{2\pi}\right)^{2}}}
\end{align}

However, time dependence of the Hamiltonian \textit{still} persists in the frame of previous Floquet observer generated by $t$. This is more geometrically realized in the premise of \textit{deformed CFT as a CFT in curved space time}\cite{Das:2022pez}\footnote{See also similar discussion in \cite{deBoer:2023lrd}-\cite{Bai:2024azk}, \cite{Jiang:2024hgt}.}, where each Floquet observer geometrize the flow through a 2d Euclidean curved background. Hence dynamical phase transition could also geometrize time dependent background or spacetime fluctuation with respect to the observer of previous phase. In the usual Floquet CFT, this is previously understood as connecting the heating and non-heating phase by a phase boundary. It is quite natural to expect that the CFT observer in the previous background(heating phase) might be materialized to a new background(non heating phase) after a finite time period. For instance, in our simpler model of periodic drive as explained above, $t'$ could be understood as $(t=nT)\rightarrow (t'=n'T=nT')$\footnote{Even though this is a very rough and simplistic model, one can not ignore such possibility for the discussion.}. Hence after $n'$ number of drive, the previous Floquet observer may describe a new background with respect to his/her own Floquet reference clock $t'$. We will explicitly demonstrate one such possibility while connecting it to the closed universe like dS.

\subsection{Before Page time} \label{sec2.2}
Nevertheless, we now \textit{return} to modular quantization in the context of BTZ, where we have seen after `Page time', there is a breakdown of EFT which can be reinterpreted as a dynamical phase transition from heating to non-heating phase. Before Page time, the geometric description of two-sided AdS-Rindler could be well understood from the conformal vacuum dominance corresponding to holographic `closed string' channel. In other words, this possibly be the version of trivial `interior' for two sided case where one of the fixed points is mapped to the bifurcating horizon as we discussed in section(\ref{intro})\footnote{Here two exterior region is connected via a \textit{trivial ER bridge}}. This is similar to the discussion on \textit{one-dimensional Hilbert space} of interior or closed universe \cite{Usatyuk:2024mzs}-\cite{Wei:2025guh}. On the other hand, if we want to describe single exterior with a \textit{non trivial} interior of a BTZ\footnote{To do that, one also consider the image sum from the second exterior boundary corresponding to the other side of the $\theta$ contour.}, we must incorporate the second exterior degrees of freedom  within the interior, while the time should be described by \textit{same} modular time. As we described in the introduction, this is how the `open string' channel BCFT has been described. We can see that this is consistently possible once we change $l_{AdS}\rightarrow il_{dS}$ inside the interior of single BTZ exterior.

We note that, the (future)interior of AdS-Rindler can be described by Kruskal coordinate$(u,v)$ as a coordinate change from (right)exterior $(u,v) \rightarrow (-u,v)$ \cite{OrtizHernandez:2011onw}. In terms of  Eddington-Finkelstein-like coordinates $(t,\psi)$, the coordinate change can be described as $t\rightarrow t+\frac{i\pi\beta}{2}$, $\psi \rightarrow \psi-\frac{i\pi\beta}{2}$. Under this analytic continuation, the bulk AdS$_{2}$ slicing $(r,t)$ or $(\psi,t)$ on constant $\theta$ of AdS-Rindler, will be mapped as $ds^{2}|_{AdS_{2}} \rightarrow \tilde{ds}^{2}=-l_{AdS}^{2}r_{h}^{2}\frac{-dt^{2}+d\psi^{2}}{\cosh^{2}(r_{h}\psi)}$. Upon changing $l_{AdS}\rightarrow il_{dS}$, one would end up with the half of the 2d static patch in dS with the range of $\psi:(0,\infty)$, where the pole is located at $\psi=0$. While connecting it to modular quantization, the same dS$_{2}$ geometry is described with an effective cosmological constant $\frac{r_{h}}{l_{dS}}$ for fixed $l_{dS}$\footnote{We must note that here the large BTZ radius $r_{h}\propto\Lambda\sqrt{d}$.}. Interestingly, the boundary of AdS-Rindler $r\rightarrow\infty$ maps to the pole under this analytic continuation. Interestingly, this is also visible in semiclassical de-Sitter physics ($d\geq 4$) for the appearance of non-normalizable modes of scalar fields at the poles \cite{Anninos:2011af}.

Hence the \textit{same CFT observer(s)} corresponding to `open string' channel under modular quantization, can be used to describe the `non trivial' interior upto Page time. We have used this fact to discuss the `open string' channel CFT in Lorentzian description in section (\ref{intro}). As we noted there, this must be equivalent to the two-sided AdS-Rindler with trivial interior picture. Hence, to describe an equivalent picture with non-trivial interior connected to the \textit{single} exterior of BTZ\footnote{To make this picture equivalent to two-sided case, the connection can \textit{only} be understood by Dirichlet stretched horizon.}, one need to use $l_{AdS}\rightarrow il_{dS}$. The inside-out equivalence is thus justified through the modular quantization on a circle. We suspect, this observation may lead to an explanation of the dS-BTZ connection \cite{Anninos:2011af}, where \textit{in the same time parameter $t$}\footnote{Being the complement part of the algebra, the Lorentzian time direction must be reversed as being the generator of boost.}, a dS$_{d}$ static patch could be Weyl equivalent to a BTZ\footnote{I thank Udayan Satpathy for a discussion on this.}. We hope to explore it more in future. We again note, this description is only valid upto Page time, when in the Floquet reference frame, the Hamiltonian is described by the fine tuned modular Hamiltonian.

\subsection{After Page time} \label{sec2.3}
As we explained earlier that, after the Page time or after the phase transition, the new vacuum in the holographic `closed string' channel is geometrized to a conical defect geometry via boundary gravitons with global time translation symmetry in the \textit{same} exterior time. However, this seems quite absurd to describe this geometric change from a horizon to a horizonless defect geometry(with compact $\theta$) as a breakdown of EFT which also includes the finite $\epsilon$ or finite $G_{N}$ effect. Also we have noticed that the EXotic stretched horizon profile of AdS-Rindler exterior could capture similar erratic temporal behavior as a finite $\epsilon$ effect. Hence, the only possibility to make a meaningful statement in the description of single sided BTZ with single exterior is that, the exterior part is connected to the interior by an EXotic stretched horizon. However, as we observed, the two geometries are related to an analytic continuation, which is also manifested in the description of contours or curves generated by heating phase Hamiltonian to non-heating phase Hamiltonian. Hence the natural description would be to change $r\rightarrow it'$, $t\rightarrow ir'$ to provide a coherent description of it for the `open string' CFT lives in the interior. In doing so, we get
\begin{align}
    ds^{2} = -\left[-\frac{dt'^{2}}{t'^{2}+r_{h}^{2}}+(t'^{2}+r_{h}^{2}) dr'^{2}\right]; \; \text{at constant }\theta  
\end{align}
Upon changing $l_{AdS}\rightarrow il_{dS}$, one can identify the metric as the global dS$_{2}$ metric at constant $\theta$. The oscillatory behavior in such geometry has already been discussed in literature\footnote{see for instance \cite{Cadoni:2002kz}}. On the other hand, this behavior exactly matches with the analytic continuation of $t\rightarrow i\psi$, $\psi\rightarrow it$ for dS$_{2}$ static patch metric which we obtained in the last section. However, we must treat this $t$ parameter to be \textit{different} than that of the static patch observer time\footnote{This is also suitably justified via the time generated by a different Floquet Hamiltonian as we will discuss.}. For the cluttering of notation, we will denote it to be the same $t$ parameter. By doing so, we get the effective Lorentzian metric $\tilde{ds}^{2} \rightarrow \hat{ds}^{2} = \frac{-dt^{2}+d\psi^{2}}{\cos^{2}(\frac{r_{h}}{l_{dS}}t)}$. The two description will be exactly matched by taking $t'=r_{h}\tan\frac{r_{h}}{l_{dS}}t$. This global dS$_{2}$ metric has no observer horizon and $t:(-\frac{\pi}{2},\frac{\pi}{2})$. However, we note that the conical defect is now shifted to $t'=0$ and hence $t=0$. Since we have to consider finite $\epsilon$ effect as appeared in the coefficient of the state $|h\rangle$ along with finite $-\mathcal{O}(\epsilon)$ boundary term, it is natural to think of capping off the singularity by placing a boundary in time at $t=\epsilon$. Such a stagnation point in time could be understood from the Floquet CFT description on strip in which, there is a natural boundary in the Euclidean time.

The corresponding Floquet Hamiltonian for the inside observer will be:
\begin{align}
 H^{dS}_{nh}=\alpha'L_{0}+i\beta'(L_{1}-L_{-1}) ; \;  \sqrt{\alpha'^{2}-4\beta'^{2}}=\frac{\Lambda\sqrt{d}}{\pi} ,
\end{align}
 which acts on the strip vacuum. Along the line of \cite{Das:2025eez}, one can easily check that the effective 2d geometry generated by the Floquet time will be the same global dS$_{2}$ geometry after mapping the metric on UHP($z,\bar{z}$) or AdS$_{2}$ Poincare\footnote{The metric is of the form $ds^{2}_{UHP} = -4l_{AdS}^{2}\frac{dz d\bar{z}}{(z-\bar{z})^{2}}$} to the proper time frame ($\omega,\bar{\omega}$) adapted by the Floquet observer, as well as by changing $l_{AdS}\rightarrow il_{dS}$. In particular, the map is given by: $z=\frac{i\sqrt{D}}{\beta}\tanh\sqrt{D}\omega$, with $\omega=s+i\theta$ and $\sqrt{D}=\sqrt{\alpha'^{2}-4\beta'^{2}}$. Also one need to change $s \rightarrow i(t+\frac{\pi}{2})$ following the usual rule. One can check that a consistent BCFT can not be defined using such Floquet Hamiltonian as it does not preserve the UHP boundary $(z=\bar{z})$ along the line of \cite{Das:2025eez}. Fortunately, if one restrict the CFT on the right half plane(RHP) with the boundary $z=-\bar{z}$, it can still define a BCFT for which the conformal boundary condition will be given as $T(z)=-\bar{T}(\bar{z})$ at $z=-\bar{z}$. This would need a further detailed study for Floquet CFT quantization on RHP or Euclidean time strip \footnote{This is naturally understood from a similar global quench set-up by Calabrese-Cardy \cite{Calabrese:2006rx}, \cite{Calabrese:2016xau}.}. Nevertheless, purely treating it like a quench problem $e^{-H^{dS}_{nh}}|0\rangle_{S}$, one can still compute correlators etc. Here $|0\rangle_{S}$ is the strip vacuum. The main point we want to emphasize is that, the temporal behavior of correlators will be periodic in Lorentzian time.

We should note that, this description of non-heating phase Hamiltonian $H^{dS}_{nh}$ acting on the strip is different from the previously argued $H_{nh}$ acting on the conformal vacuum on cylinder. However, both of them are connected through the inside-out geometry as well as role-reversal of space and time as we argued. 

Interestingly, there is a change of $\beta' \rightarrow i\beta'$ for the inside Floquet observer description. This different nature is not surprising, since we have already mentioned that, \textit{only} upto Page time the two observers(inside-out) have same time described by the same modular Hamiltonian which is described by gluing two(inside and outside) wedges. Hence the change in phase or the post-Page transition of $|0\rangle\rightarrow |h\rangle$ is explicitly understood from the point of view of interior Floquet observer. The exterior description is also understood by EXotic stretched horizon as we claimed. Hence, from the outside, stretched horizon and the encoded boundary condition would play the role of an \textit{observer}. This is also consistent with AdS/CFT in the light of modular quantization, where the holographic `closed string' channel CFT lives at the boundary and asymptotic observers are dressed with modular time.


\subsubsection{During the transition time}\label{sec2.3.1}
As we argued before, being a dynamical phase transition, it is natural to think that two different phases are connected by \textit{some intermediate transition line}\footnote{In the usual Floquet CFT, this is the phase boundary for which $\sqrt{d}=0$.}. This is very naturally understood from geometrization of Floquet observer through 2d curved background. Hence to understand the absurdity of the `sudden' transition from Dirichlet to EXotic stretched horizon or equivalently the interior dS$_{2}$ static patch to global dS$_{2}$ patch, we need to understand the intermediate transition phases. This intermediate transition could be guessed from the quantization contour itself. For instance, in heating phase we have the map from complex plane to Floquet reference frame: $z=\Lambda\sqrt{d}\cot\Lambda\sqrt{d}(s+i\theta)$, where $s$ is the Euclidean time or $s=it$. On the other hand, the non heating phase is defined by $z'=i\Lambda\sqrt{d}\coth\Lambda\sqrt{d}(s+i\theta)$. To get $z \rightarrow z'$, \textit{at least} one intermediate step could be $\tilde{z}=\coth\Lambda\sqrt{d}(\theta+is)$, which is obtained by $z\rightarrow i\tilde{z}$. In other word, to make the analytic continuation in $s,\theta$ manifest from heating to non heating, one first need to do the analytic continuation of $z\rightarrow iz$ in the space of contours in complex plane. Since the interior dS$_{2}$ static patch is described with a strip boundary at $\theta = 0$, we have to find a Floquet Hamiltonian which acts on strip vacuum. 

From the previous discussion, this is also observed as:
\begin{align}
    \alpha L_{0}+\beta(L_{1}+L_{-1}) \underbrace{\longrightarrow}_{\beta(L_{1}+L_{-1})\rightarrow i\beta'(L_{1}-L_{-1}); \; \alpha \rightarrow \alpha'} \alpha' L_{0}+i\beta'(L_{1}-L_{-1})
\end{align}
Here, we will discuss one intermediate step $\gamma(L_{1}+L_{-1}) \rightarrow i\gamma(L_{1}-L_{-1})$, where $\gamma$ will be consistently defined.

To obtain the $\gamma$ consistently, we need to make the following analytic continuation in the description of AdS$_{2}$-Rindler wedge(at constant $\theta$) while making $(r,t)\rightarrow(t,r)$ and $l_{AdS}\rightarrow il_{dS}$. We will justify this in a moment.

By doing so, e will end up with
\begin{align}
    ds^{2} = -\frac{l_{dS}^{2}dt^{2}}{t^{2}-r_{h}^{2}}+\frac{(t^{2}-r_{h}^{2})}{l_{dS}^{2}}dr^{2}
\end{align}
Again we should keep in mind that the time parameter $t$ is different than the usual static patch time. This metric is described as the upper Milne wedge in the literature \cite{Maldacena:2019cbz}, \cite{Dey:2025osp}. We can see that this assumption will indeed be valid for a very small but finite time. Notably, by taking $z \rightarrow iz$, the modular Hamiltonian part $\gamma(L_{1}+L_{-1})$\footnote{Here, the infinitesimal conformal generators corresponding to $L_{n}$ is described by $l_{n}=z^{n+1}\partial_{z}$.} changes to $i\gamma(L_{1}-L_{-1})$. Here we took $\gamma$ to be some coefficient which appears in the subpart of the Floquet Hamiltonian while changing the phase. This is same as changing $(r,t) \rightarrow (t,r)$ in the Lorentizan description as we claimed above.

In \cite{Das:2025eez}, we have studied such Floquet Hamiltonian dynamics on strip\footnote{This was motivated from a time-dependent result obtained in \cite{Banerjee:2024zqb}, in the context of entanglement asymmetry in the presence of CFT with global charge.} describing such 2d Milne patch. The Floquet Hamiltonian we took $H_{M}=i\gamma(L_{1}-L_{-1})$ on a strip. The 2d Milne metric($t,r$) can be conformally related to the following form via the map $t=r_{h}\coth\left(\frac{r_{h}}{l_{dS}}s\right)$, $\hat{r}=\frac{r}{l_{dS}}$:
\begin{align}\label{Milne metric}
  ds^{2}|_{Milne} = r_{h}^{2}\frac{-ds^{2}+dr^{2}}{\sinh^{2}\left(\frac{r_{h}}{l_{dS}}s\right)}  
\end{align}
If we geometrize the flow generated by $H_{M}$ by $(s_{E},r)$ as in \cite{Das:2025eez}, the UHP metric is mapped to a Milne wedge upon analytic continuation of $s_{E}\rightarrow s$ and $l_{AdS}\rightarrow il_{dS}$:
\begin{align}
    ds^{2}_{M} = 4l_{dS}^{2}\gamma^{2}\frac{-ds^{2}+dr^{2}}{\sinh^{2}(2\gamma s)}
\end{align}
To match with the analytically continued Milne wedge metric (\ref{Milne metric}), we need to identify:
\begin{align}
    \gamma=\frac{r_{h}}{2l_{dS}}
\end{align}
We have observed in \cite{Das:2025eez}, that this Hamiltonian flow explicitly breaks conformal boundary condition on the UHP. However, as we mentioned in the last section, one can also see that the BCFT can be consistently defined on RHP at $(z=-\bar{z})$ \footnote{See also a related discussion in the context of (Lorentzian) BCFT in moving mirror \cite{Akal:2021foz}.}. Nevertheless, we constructed a Cardy-Calabrese global quench type setting, where $\frac{\pi}{\gamma}$ played the role of cut-off. This is because, the Euclidean time strip generated by the Hamiltonian quantization contour has length $\frac{\pi}{\gamma}$. To connect with the global quench set-up, the strip length must be taken as the cut-off. \footnote{Interestingly, unlike the global quench set-up, the Floquet Hamiltonian dynamics of $H_{M}$ itself generated such a cut-off scale instead of interpreting it as an inverse scale of mass-gap for an initial gapped Hamiltonian.}. Here we took a direct approach in a spirit of global-quench problem without quantizing the Hamiltonian. Indeed, we have seen that $\gamma \rightarrow \infty$ as $r_{h}\rightarrow \infty$. Thus the cut-off is only meaningful when $\gamma,r_{h} \rightarrow \text{very large}$ but finite. In other words, by comparing with the global quench set-up, the emergence of $\epsilon$ cut-off or boundary in Euclidean time is \textit{natural} from this description. In \cite{}, we have studied a generic time evolution of a state:
\begin{align}
    |M\rangle = e^{-H_{M}}|0\rangle_{S}
\end{align}
Here $|0\rangle_{S}$ is the strip conformal vacuum which is defined on the UHP boundary $z=\bar{z}$. Since $H_{M}$ does not preserve the boundary condition, it must have time dependence. 
The map of the diffeomorphism generated by such Hamiltonian on Euclidean UHP($z,\bar{z}$) will generate the following curve\cite{Das:2025eez}:
\begin{align}
  z=-\coth \gamma(\phi+is_{E}), \; \bar{z} = -\coth \gamma(\phi-is_{E}), \; \text{where} \; z=\bar{z} \implies s_{E}=0  
\end{align}
Unfortunately, in \cite{Das:2025eez}, we find the stress tensor under such conformal map has negative vacuum energy, which was technically wrong. Since, to properly find the Schwarzian derivative, one need to map it as the following:
\begin{align}
    z=i\cot \gamma(s_{E}-i\phi)\equiv i\cot\gamma\omega
\end{align}
This is because, the UHP is taken as $z=\tau+ix$ and hence one need to maintain the same Euclidean space-time symmetry in the conformal frame $\omega$. One can check, under the above mapping the vacuum energy becomes:
\begin{align}
    \langle M|T(\omega)|M\rangle = \frac{c\gamma^{2}}{12}
\end{align}
This is consistent with dS vacuum energy\footnote{In \cite{Das:2025eez}, we mistakenly denoted it as `downlifting' of AdS$_{2}$ vacuum. Here, we have seen, this is indeed the \textit{uplifting} the strip or AdS$_{2}$ vacuum.}. The important results obtained in \cite{Das:2025eez} is the one-point and two point correlation function as well as entanglement entropy under such time-dependent Floquet evolution. The results are similar to that of a global quench in CC state. The sole difference lies in the construction of state. In standard global quench or CC set-up \cite{Calabrese:2006rx}, the state in constructed out of a conformal boundary state with an exponential cut-off factor, where the Hamiltonian is taken to be that of radial quantization or $L_{0}$. Mathematically, it relates the quenched state as $|CC\rangle = e^{-\epsilon H}|B\rangle_{\epsilon}$. Here on the other hand, we have a conformal vacuum on strip, which is quenched by a Floquet Hamiltonian as $e^{-H_{M}}|0\rangle$. We have seen $H_{M}=\gamma(i(L_{1}-L_{-1}))$ inherently imposes a cut-off in the $|CC\rangle$ by $\frac{\pi}{\gamma}$, which may play the role of $\epsilon$. One may wonder, whether some version of `open closed string' duality could make two description equivalent. To see that, one may need to quantize the $H_{M}$ on RHP as we mentioned, which is beyond the scope of this current note.

Nevertheless, the main result is the emergence of \textit{steady state} after a finite time, where the linear growth of entanglement entropy saturates to a thermal steady value. Even though, we have not precisely computed the exact time of reaching such saturation point\footnote{As noted in \cite{Das:2025eez}, this will depend on the position of the probe operator.}, it is still argued to be finite with $t>>\frac{\pi}{\gamma}\sim \frac{2\pi l_{dS}}{r_{h}}$. However, the steady state should be \textit{transient}, due to further change in dynamical phase from our previous discussion to reach the non-heating phase. Also, we should note that, the current Floquet Hamiltonian $H_{M}$ also lies to the \textit{heating phase}.

Now the crucial point is whether we could interpret such linear in time growth of entanglement entropy \cite{Das:2025eez} corresponding to interior observer from the outside. We discuss the following three possibilities to the best of our understanding:
\begin{itemize}
    \item Going back to discussion on \textit{special} modular Hamiltonian $H_{sp}$, we see that time reversal symmetry may have a direct consequence for such step. This Milne wedge has wormhole like description if one consider \textit{two-sided} set-up, which might be holographically constructed in a time-dependent EPR state or by doing $t \rightarrow -t$ on both wedges\footnote{In other words, by breaking boost invariance, one may need to evolve both side in the same time direction.}. See for instance \cite{Almheiri:2019yqk}, for such construction in the context of JT gravity. From such linear in temporal growth of entanglement entropy, we may wonder how such description is possible (even for a finite time) in the presence of Dirichlet stretched horizon which separates the outside from inside as in the previous heating phase description for single sided BTZ. One may speculate that this is possibly related to the EFT breaking at the Page time description in the `open string' channel, in which we have discussed that a massless scalar would take Page time to reach the stretched horizon. One may suspect that this could make the Dirichlet stretched horizon \textit{unstable}. Of course, from the equivalent `closed string' picture, we have explained that the presence of edge state is the reason for gravitational backreaction. Hence one may think that for a very small but finite time, the Dirichlet stretched horizon \textit{decays or disappears} and hence a huge correlation between inside and outside appears. However, from the final result of our description, we know that such instabilty occurs for finitely small time and then it should materiliaze to a EXotic stretched horizon. Hence, the final mechanism leading to unitarity, is not clear from this picture.

    \item Another possibility could be inspired from Hartman-Maldacena type construction \cite{Hartman:2013qma}, in which the linear growth of EE in CC state or pure state black hole is reinterpreted as placing an end-of-the world brane inside the interior\footnote{This is precisely motivated from the fact that the dual CFT description has boundary in Euclidean time. See also similar description in the context of JT gravity \cite{Penington:2019kki}.}. If we connect such possibility to our description, it might suggest that the effect of backreaction will be to shift the Dirichlet stretched horizon inside the interior. For that, one need to use \textit{negative shock} or some exotic massive scalars for which the normal mode frequency becomes negative or $\omega<0$. This is precisely because one need to use $r_{h} \rightarrow r_{h}(1-\frac{E}{2M})$. However, we have already discarded those previously from our unitary description consistent with gravitational backreaction satisfying null energy condition.

    \item The third possibility to explain it is the backreaction of the positive shockwave effect from the outside, which in turn changes the interior non locally\footnote{This non-locality is clearly not geometric.}. To make evidence for this claim, we will compute the overlap of wavefunction between normal mode changing $\phi_{H}$ and the same field with EXotic stretched horizon boundary condition in appendix (\ref{B}). We will see that the overlap is $\neq 1$ and explicitly \textit{time dependent}. 

\end{itemize}

Among these three possibilities, we stick to the third one which respect unitarity as well as breakdown of EFT. The main reason behind this is an inside-out observer(s) equivalence without assuming any geometric non-locality, as a central motivation for our set-up. Albeit, this is precisely motivated from the isomorphism between $\mathcal{H}_{int}$ and $\mathcal{H}_{edge}$.

\subsection{Summary} \label{sec2.4}
We have presented a very rough and model picture where a dynamical phase transition could describe EFT breakdown after Page time with a geometric understanding. However, we have discussed the effect after Page time and \textit{one} intermediate step during the phase transition. In a more controlled way, the full picture of the interior or dS observer could be understood from a Floquet Hamiltonian under certain drive(periodic or quasi periodic or random) protocol, having the following form:
\begin{align}
    H_{F} = \alpha L_{0}+\beta(L_{1}+L_{-1})+i\gamma(L_{1}-L_{-1}); \; e^{-H_{F}}|0\rangle_{S}
\end{align}
Starting with the static patch, one have $\gamma=0$ and $\sqrt{4\beta^{2}-\alpha^{2}}=\frac{\Lambda\sqrt{d}}{\pi}$. During the phase transition, one intermediate step will be $\alpha=\beta=0$ and $\gamma=\frac{\Lambda\sqrt{d}}{\pi}$. Consequently, there will be underlying transition of the Floquet Hamiltonian as follows:
\begin{align}
    i\gamma(L_{1}-L_{-1}) \rightarrow \dots \rightarrow \alpha' L_{0}+i\beta'(L_{1}-L_{-1})\; \text{with} \; \sqrt{\alpha'^{2}-4\beta'^{2}}=\frac{\Lambda\sqrt{d}}{\pi}
\end{align}
This will also include one phase with $\tilde{\alpha}L_{0}+i\tilde{\beta}(L_{1}-L_{-1})$ with $\sqrt{\tilde{\alpha}^{2}-4\tilde{\beta}^{2}}=0$. This is the so-called phase boundary line in usual Floquet CFT, which one can check to correspond \textit{flat slicing} of dS$_{2}$. However, all these transition periods will be the effect observed by initial heating phase observer(in dS) in different time dependent backgrounds generated by different notion of Floquet observer time as we have argued $(nT':nT \rightarrow n'T)$ with $n'T=nT'$. 

Hence we have seen that the `open string' picture or the modular quantization along with the dynamical phase transition would provide us a coherent picture of post Page breakdown as well as an explicit dS connection from the evolution of an equivalent single sided BTZ black hole with stretched horizon and interior dS core. While the outside observer can be understood from the stretched horizon and the encoded boundary condition correspond to gravitational backreaction and breakdown of EFT; the inside observer and the evolution will be understood from the dynamical phase transition of Floquet CFT on strip. The real surprise comes from one-sided BTZ description\footnote{We again emphasize that in this note, we have precisely argued that the complete dual description of the modular frame on circle should be given by the one-sided BTZ with dS core. In an `equivalent' two-sided classical AdS-Rindler background, `ER bridge' will always be trivial and manifest factorization in $\epsilon \rightarrow 0$ or in semiclassical limit before Page time. However, to see the finite $\epsilon$ or post-Page effect, any effective classical or geometric description for the superposition of macroscopic backgrounds is not clear to us. The reinterpretation of change in vacuum dominance in terms of dynamical Floquet frames, has clearer geometric understanding in terms of single sided BTZ with dS core, as we argued.} with an `independent' interior in terms of dS core\footnote{This is of course exceptional for BTZ as we argued.}, which could also be effectively captured from the outside through stretched horizon profile and encoded boundary condition. We have also noted that the appearance of the dS core is not just a mathematical artifact, rather the geometric mapping of fixed points have forced us to construct it within the `open string' channel. Clearly, such a notion of non-geometric non-locality\footnote{We may call it as `quantum wormholes'. Interestingly, in the appendix (A) of \cite{Das:2026npy}, we discussed one particular realization of quantization contour, where the effect of fixed point or the associated conformal boundary could be avoided to get a Virasoro algebra, (conformally) similar to that of radial quantization with the exception of a zero central charge. We have argued that such contour does not contribute to the thermal entropy or Cardy entropy in high temperature(or infinite volume) limit and hence, we do not expect any classical analogue for such path in the thermodynamic limit. One might speculate that, when the fixed point of the flow is replaced by boundary primary, such a deformed contour could be mathematically well-defined. We have also argued that the existence of such primary edge modes have a precise meaning from finite $\epsilon$ or finite volume effect.} in terms of observer(s), is not originated purely due to entanglement or any similar non-local measure of correlation. We expect, this is related to the discussion on magic or non-stabilizerness of a quantum state \cite{Cao:2023mzo}-\cite{Mathur:2026zml}, which is directly reflected through the presence of non-zero edge modes of one-sided modular Hamiltonian. We have also argued that the presence of such states are directly related to the gravitational backreaction, which is also consistent with the proposal of backreaction is magical \cite{Cao:2024nrx}. We must also note that, to describe such non-trivial interior as well as non-locality of observers, we have not used any kind of ensemble average of microscopic theories or average over couplings in the current framework. Also our construction as well as the use of channel duality is independent of any top-down realization. Nevertheless, we believe our results strongly suggest on why large black hole and it's evolution can be described by a unitary quantum system, when we view it in the premise of modular quantization as well as dynamical phase transition of Floquet CFT.

The Lorentzian description of the `open string' channel might provide a natural realization for black hole plus bath system\footnote{We have also noted the Dirichlet stretched horizon or the conformal fixed point boundary reproduce explicitly smooth horizon HHI correlator.} as recently discussed in \cite{Almheiri:2026ayf}. It will be interesting to explore it further. In our description, we have seen how a large $c$ holographic `closed string' channel can be consistently described where the large gap of boundary primaries is manifested from the existence of zero mode primaries in $\epsilon \rightarrow 0$ limit of `open string' channel. In other words, the apparent non-isometric mapping to dual `closed string' vacuum(in $\epsilon \rightarrow 0$ limit) has a direct explanation from the modular quantization.  

Interesting future direction also includes to explore a detailed quantization of SL$^{q}(2,\mathbb{R}$) Floquet Hamiltonian \cite{Porey:2026wgb}, in the spirit of studying multi-center black holes as well as multipartite entanglement entropy. We also expect there could be some interesting features for dS physics, which could be understood from that. We would also want to study near-extremal black holes in the premise of Floquet CFT to understand the extremal limit as well as any breakdown of EFT from the modular quantization and Floquet CFT point of view. 

\textbf{\textit{AI Disclosure Statement:}} I have not used AI for any discussion, calculation, ideas or content related to this present note. Being an orthodox human author, I strongly believe that science and it's progress is a collective human effort.

 \appendix

 \section{Details of Klein-Gordon normalization and overlap of wavefunction} \label{A}
 One of the key results of this note is the explicit study of non-zero edge modes of CFT modular quantization while connecting it to the breakdown of EFT after Page time for BTZ. To be more precise, we have argued that to capture the non-perturbative or finite $\epsilon$ effect, we need to include certain bcc primaries in the dual `closed string' channel with an exponentially(in entropy) small probability. Using the dynamical phase transition, we have geometrized such states in the `closed string' or gravity description as non-trivial interior with dS core or equivalently an EXotic stretched horizon in exterior or `open string' picture. To justify the claim of boundary condition changing operation as the $\epsilon \rightarrow 0$ effect, here we will study the Klein-Gordon normalization of free scalar fields in stretched horizon background of BTZ. Following \cite{Burman:2023kko}, we will review that, while at finite $\epsilon$, \textit{only} Dirichlet stretched horizon can be consistently constructed, in the $\epsilon \rightarrow 0$ limit, there will be no restrictions on boundary condition for a well-defined regulated Klein-Gordon norm for free scalars in a stretched horizon background.
 
\subsection{Klein Gordon normalization at finite $\epsilon$ vs at $\epsilon \rightarrow 0$ for stretched horizon background of BTZ}\label{A.1}
In \cite{Burman:2023kko}, the Klein-Gordon normalization for free massless scalar field in BTZ with stretched horizon background\footnote{A more refined version has been discussed in \cite{Das:2026npy}, as we already mentioned earlier.} has been obtained at finite $\epsilon$. Here, by finite $\epsilon$, we mean that we will retain only $\mathcal{O}(\frac{\epsilon}{r_{h}})$ part in the perturbative expansion of field around $\frac{\epsilon}{r_{h}}$. In other words, here we assume the perturbative expansion $\left(1+\frac{\epsilon}{r_{h}}\right)^{m}\approx 1+m\frac{\epsilon}{r_{h}}$. Interestingly, to do that, it has been observed that the K-G normalization can \textit{only} be well-defined in the presence of Dirichlet boundary condition at stretched horizon $r=r_{h}+\epsilon$. The details has been given in the appendix-C of \cite{Burman:2023kko}. Here, we will see if we could ignore the finite $\epsilon$ term while taking $\epsilon \rightarrow 0$ limit, the normalization condition will be well-defined (upto a regulator) without restricting to any boundary condition. We believe, this is crucial in the context of emergence of boundary primaries in $\epsilon \rightarrow 0$ limit in the context of modular quantization. 

To begin with, we consider the mode expansion of free scalars of mass $m$ 
    \begin{align}
    \phi(r,t,\theta)
    =
    \frac{1}{\sqrt{r}}
    \sum_{\omega,J}
    \;
    e^{-i\omega t}e^{iJ\theta}
    \phi_{\omega,J}(r).
\end{align}
Following \cite{Burman:2023kko}, using the normalizability at the boundary $r\rightarrow\infty$, the radial part of the solution $\phi_{\omega,J}(r)$ becomes:
\begin{align}
    \phi_{\omega,J}(r) &= C_{\omega,J} r^{\frac{1}{2}-iJ}(r^{2}-r_{h}^{2})^{-\frac{i\omega}{2}}e^{-\frac{i\pi}{2}(1-i\omega-iJ+\nu)}\left(\frac{r}{r_{h}}\right)^{-\left(1-i\omega-iJ+\nu\right)} \nonumber \\
    & \times \frac{\Gamma\left(\frac{1}{2}(1+i\omega+iJ+\nu)\right)\Gamma\left(\frac{1}{2}(1-i\omega+iJ+\nu)\right)}{\Gamma(1+\nu)\Gamma(iJ)}\nonumber \\
    & _{2}F_{1}\left[\frac{1}{2}(1-i\omega+iJ+\nu),\frac{1}{2}(1-i\omega-iJ+\nu),1+\nu;\frac{r_{h}^{2}}{r^{2}}\right]
\end{align}
Here $C_{\omega,J}$ is the undetermined normalization constant, which was fixed from Klein-Gordon normalization. We have also used $(\frac{\omega l_{AdS}^{2}}{r_{h}},\frac{Jl_{AdS}}{r_{h}})\rightarrow(\omega,J)$ for the rest of the part. To use the boundary condition at $r=r_{h}+\epsilon$, we need to expand $\phi_{\omega,J}(r)$ at $r=r_{h}+\epsilon$. By using the hypergeometric identity:
\begin{align}\label{radial expression}
  &  _{2}F_{1}\left(\frac{1}{2}+a,\frac{1}{2}+b,1+\nu;z\right)|_{z=1-\epsilon} \nonumber \\
    &= -\pi\csc[(a+b-\nu)\pi]\Gamma(1+\nu)\nonumber \\
    &\times\left[-\frac{1}{\Gamma\left(1+a+b-\nu \right)\Gamma\left(\frac{1}{2}-a+\nu\right)\Gamma\left(\frac{1}{2}-b+\nu\right)} +\frac{(\epsilon)^{-a-b+\nu}}{\Gamma\left(\frac{1}{2}+a\right)\Gamma\left(\frac{1}{2}+b\right)\Gamma\left(1-a-b+\nu\right)}\right]+\mathcal{O}(\epsilon),
\end{align}
we end up with
\begin{align}
    \phi_{\omega,J}(r)|_{r=r_{h}+\epsilon} = C_{\omega,J}\left[e^{i\frac{\omega}{2}\log\frac{r_{h}}{2\epsilon}}P_{1}+e^{-i\frac{\omega}{2}\log\frac{r_{h}}{2\epsilon}}Q_{1}\right]
\end{align}
Here,
\begin{align}
   & P_{1} = -\frac{\pi\csc(-i\pi\omega)2^{-\frac{i\omega}{2}}e^{-\pi(\omega+J)}e^{-\frac{i\pi}{2}(1+\nu)}r_{h}^{\frac{1}{2}-i(\omega+J)}\Gamma\left(\frac{1}{2}(1-i\omega+iJ+\nu) \right) }{\Gamma(iJ)\Gamma(1-i\omega)\Gamma\left(\frac{1}{2}(1+i\omega-iJ+\nu) \right)} \nonumber \\
 &   Q_{1} = \frac{\pi\csc(-i\pi\omega)2^{-\frac{i\omega}{2}}e^{-\pi(\omega+J)}e^{-\frac{i\pi}{2}(1+\nu)}r_{h}^{\frac{1}{2}-i(\omega+J)}\Gamma\left(\frac{1}{2}(1+i\omega+iJ+\nu) \right) }{\Gamma(iJ)\Gamma(1+i\omega)\Gamma\left(\frac{1}{2}(1-i\omega-iJ+\nu) \right)} 
\end{align}
It is now expected that whatever boundary condition one should impose at $r=r_{h}+\epsilon$, the frequency must be discretized at finite $\epsilon$. The Dirichlet boundary condition has been explicitly studied in \cite{Burman:2023kko},\cite{Krishnan:2023jqn}, for which $\omega_{n,J}$ includes $J$. However, as we mentioned previously, $J$ must have an upper limit $J_{cut}$ sourced by boundary cut-off of AdS-Rindler. It can be fixed via semiclassical input like entropy\cite{Das:2026npy}\footnote{See also \cite{Gayari:2026jwn}, for other discussion on the source of $J_{cut}$ and it's fixing.}. As argued in \cite{Burman:2023kko}, the upper limit of $J$ or $J_{cut}$, which is much smaller than $\log\left(\frac{r_{h}}{\epsilon}\right)$, would make one to approximate $\omega_{n,J}\approx\omega_{n}$. Along the line of \cite{Burman:2023kko}, to fix $C_{\omega,J}$, we will use the normalization of Klein-Gordon inner product:
\begin{align}
    \int^{\infty}_{r_{h}+\epsilon}dr \frac{l_{AdS}^{2}}{r^{2}-r_{h}^{2}}\phi_{n,J}(r)\phi^{*}_{n',J}(r)=\delta_{nn'}
\end{align}
We should note that, without the stretched horizon cut-off, the above integral blows up due to near horizon infinite fluctuation\footnote{The sources of the infinities are coming from both $\phi_{\omega,J}$ and the denominator of the integrand. In other words, to make a well-defined Hilbert-space in the fixed background of AdS-Rindler, one must impose stretched horizon cut-off. Even though, at this level such a cut-off is imposed as a regulator, the finite $\epsilon$ Dirichlet boundary condition would make it special. This is also motivated from modular quantization, where one could only define a BCFT by placing conformal boundary near fixed point \cite{Das:2024mlx}-\cite{Das:2026npy}.}. By putting the (\ref{radial expression}) and using reality condition of scalar field $\phi_{\omega,J}(r)=\phi^{*}_{\omega,J}(r)$ one would end up with \cite{Burman:2023kko},
\begin{align}\label{normalization equation}
    |C_{\omega,J}|^{2}e^{-\pi(\omega+J)}r_{h}^{2(1+\nu+m+n)}SS^{*}\sum_{m}\frac{(\alpha)_{m}(\beta)_{m}}{(\Delta)_{m}m!}\sum_{n}\frac{(\alpha^{*})_{n}(\beta^{*})_{n}}{(\Delta)_{n}n!}\int^{\infty}_{r_{h}+\epsilon}dr \frac{r^{-1-2(\nu+m+n)}}{r^{2}-r_{h}^{2}}=1
\end{align}
Here, 
\begin{align}
    S&=\frac{\Gamma\left(\frac{1}{2}(1+i\omega+iJ+\nu)\right)\Gamma\left(\frac{1}{2}(1-i\omega+iJ+\nu)\right)}{\Gamma(iJ)\Gamma(1+\nu)}, \nonumber \\
    &\alpha=\frac{1}{2}(1-i\omega+iJ+\nu),\beta=\frac{1}{2}(1-i\omega-iJ+\nu).
\end{align}
The integral yields:
\begin{align}
    \int^{\infty}_{r_{h}+\epsilon}dr \frac{r^{-1-2(\nu+m+n)}}{r^{2}-r_{h}^{2}} = \frac{1}{2}\log\left(\frac{r_{h}}{2\epsilon}\right)(r_{h}+\epsilon)^{-2(1+\nu+m+n)}
\end{align}
The important point we note that, while using the finite $\epsilon$ expansion, we must keep $(r_{h}+\epsilon)$ through out the whole analysis as in \cite{Burman:2023kko}. By keeping this, it has been observed in \cite{Burman:2023kko}, the only admissible boundary condition will be the Dirichlet one. Even though it is noticed for $\nu=1$, for other probe scalars with mass $\nu$, one would end up with the same conclusion as one can check explicitly. However, If we use the leading term in the above integral to be $\frac{1}{2}\log\left(\frac{r_{h}}{2\epsilon}\right)r_{h}^{-2(1+\nu+m+n)}$, we will now see that no such condition will appear to get the well-defined normalization constant $C_{\omega,J}$. We will call this as the leading order effect in $\epsilon \rightarrow 0$ effect, which provides a vital input for this note. By using this leading order effect in (\ref{normalization equation}), we get
\begin{align}
   \frac{1}{2}\log\left(\frac{r_{h}}{\epsilon}\right) |C_{\omega,J}|^{2}e^{-\pi(\omega+J)}SS^{*}\;|_{2}F_{1}(\alpha,\beta,1+\nu,1)|^{2}=1
\end{align}
Here, $|C_{\omega,J}|$ has to be regulated due to the appearance of divergent factor $_{2}F_{1}(\alpha,\beta,1+\nu,1)$. In the presence of finite $\epsilon$ effect, such divergence has been automatically regulated by the virtue of Dirichlet boundary condition which manifests a well-defined $|C_{\omega,J}|$ as in \cite{Burman:2023kko}. Here, $Re(1+\nu)=Re(\alpha+\beta)$. We may use a $\epsilon'$ regulator to complexify $\omega\rightarrow \omega^{c}\equiv (\omega-i\epsilon')$, with $1>>\epsilon'>0$. At the end of computing observables or correlators, we may use $\epsilon' \rightarrow 0$\footnote{This complexification of $\omega$ is physically motivated from the appearance of quasi normal modes(QNM) in $\epsilon \rightarrow 0$ limit.}. Here we can use the following hypergeometric identity:
\begin{align}
    _{2}F_{1}(\alpha,\beta,1+\nu,1)|_{Re(1+\nu)>Re(\alpha+\beta)} = \frac{\Gamma(1+\nu)\Gamma(1+\nu-\alpha-\beta)}{\Gamma(1+\nu-\alpha)\Gamma(1+\nu-\beta)}
\end{align}
By using $C_{\omega^{c},J}=|C_{\omega^{c},J}|e^{i\Phi}$, we can fix $\Phi$ as in \cite{Burman:2023kko}
\begin{align}
    e^{2i\Phi} = r^{i\pi(1+\nu)} r_{h}^{2i(\omega+J)}\frac{\Gamma(\beta)\Gamma(\alpha^{*})\Gamma(iJ)}{\Gamma(\beta^{*})\Gamma(\alpha)\Gamma(-iJ)}
\end{align}
By combining the above two expressions, we will end up with the similar expression for normalization as in \cite{Burman:2023kko}:
\begin{align}
   & C_{\omega^{c},J}|_{\epsilon\rightarrow 0}  \nonumber \\
   & = \frac{r_{h}^{i(\omega^{c}+J)}e^{\frac{i\pi}{2}(1-i\omega^{c}-iJ+\nu)}}{\sqrt{\log\left(\frac{r_{h}}{2\epsilon}\right)}}\left[\frac{\Gamma\left(\frac{1}{2}(1-i\omega^{c}-iJ+\nu)\Gamma\left(\frac{1}{2}(1+i\omega^{c}-iJ+\nu)\right)\right)\Gamma^{2}(iJ)}{\Gamma\left(\frac{1}{2}(1+i\omega^{c}+iJ+\nu)\Gamma\left(\frac{1}{2}(1-i\omega^{c}+iJ+\nu)\right)\right)\Gamma(i\omega^{c})\Gamma(-i\omega^{c})}\right]^{\frac{1}{2}}
\end{align}
The only difference with the $C_{\omega,J}$ at finite $\epsilon$ is the following:
\begin{align}
    C_{\omega,J}|_{\epsilon}=\left(1-\frac{\epsilon}{r_{h}}\right)^{-(1+\nu)}C_{\omega^{c},J}|_{\epsilon,\epsilon'\rightarrow0}
\end{align}
From this observation, we make the following comments:
\begin{itemize}
    \item If we compute any probe free scalar two point correlator at finite $\epsilon$ using the only admissible Dirichlet boundary condition, we will end up with the following:
    \begin{align}
       \lim_{r,r'\rightarrow\infty}(rr')^{1+\nu} \langle E|\phi_{L}(r,t)\phi_{L}(r',0)|E\rangle\approx \underbrace{\langle\mathcal{O}_{L}(t)\mathcal{O}_{L}(0)\rangle_{HHI}}_{\epsilon\rightarrow 0 \; \text{part}}+\underbrace{2(1+\nu)\frac{\epsilon}{r_{h}}.\frac{r_{h}}{\log\left(\frac{r_{h}}{2\epsilon}\right)}f(e^{it})}_{\text{finite}\; \epsilon\; \text{part}}
    \end{align}
    The $f(e^{it})$ in the $\mathcal{O}(\epsilon)$ part becomes oscillatory or quasiperiodic function of $t$ due to finite $\epsilon$ effect for which one can not convert the discrete sum into integral as we emphasized in \cite{Das:2026npy}. Interestingly, the coefficient of the part has $\frac{\epsilon}{\log\left(\frac{r_{h}}{2\epsilon}\right)}$ dependence, which in turn can be written as:
    \begin{align}
        \frac{\epsilon}{\log\left(\frac{r_{h}}{2\epsilon}\right)} \sim e^{-\frac{S_{BH}}{2}+\log(G_{N})} \sim e^{-\left(\frac{S_{BH}}{2}+\log S_{BH}\right)}
    \end{align}
For a large black hole, one can still ignore $\log S_{BH}$ term. However, this crucially defines a timescale for Unitarity restoration for the probe two point correlators as $t\sim t_{P}+t_{S}$, where $t_{P}$ is the Page time and $t_{S}$ is the Scrambling time. This finite $t_{S}$ reflects a dynamical effect even after exact Page time. This is also related to the dynamical effect of backreaction which we will discuss in the next section.
    \item The regulated normalization in the leading order of $\epsilon \rightarrow 0$ is independent of boundary condition as we noticed. We might speculate that, this is one of the reasons on why such Dirichlet stretched horizon could capture the smooth horizon correlator or HHI correlator in $\epsilon \rightarrow 0$ limit. The appearance of zero mode or zero weight primaries in the same limit(within the large mass gap) in CFT is also consistent with this fact. By the virtue of Dirichlet stretched horizon, there would not be localized excitation for light or probe (bulk) scalars in the $\epsilon \rightarrow 0$ limit.

    \item At finite $\epsilon$, if one consider heavy massive scalars, they must also satisfy the Dirichlet boundary condition to define the K-G inner product. As we noticed in section (\ref{sec1.2}), this will eventually change the normal mode spectrum and capture the gravitational backreaction through the same. However, we also noticed, this is only acceptable for a restricted mass range of $\log\nu < \mathcal{O}(\log\left(\frac{r_{h}}{2\epsilon}\right))$. The Dirichlet boundary condition or a well-defined Klein-Gordon norm at \textit{finite} $\epsilon$ therefore restricts the mass range of admissible scalars in the same background.

\item However, we have also argued that at $\epsilon \rightarrow 0$, there may exist EXotic stretched horizon, which captures the \textit{effect} of backreaction. In other words, \textit{change in normal mode in Dirichlet streteched horizon $\implies$ the unchanged normal mode in EXotic stretched horizon background}. The boundary condition is purely fixed from the CFT construction of boundary primaries. Since at $\epsilon \rightarrow 0$, the regulated K-G normalization for probe scalars does not depend on the Dirichlet boundary condition, one may compute such correlators in EXotic stretched horizon background with well-defined regulated norm. We have used this fact to set-up EXotic stretched horizon correlators which potentially show erratic temporal behavior, consistent with HHLL(under modular quantization) as we mentioned.
\end{itemize}

\subsection{Overlap of wavefunction}\label{A.2}
Here we argue that the dynamical effect of backreaction(or change in normal mode spectrum in the Dirichlet stretched horizon background) is a transition from Dirichlet to a EXotic stretched horizon profile. From the previous section, we have explicitly seen that the oscillatory behavior is visible after a time scale $t=t_{P}+t_{S}$, little higher than the Page time. We have also argued that a massless particle will take a time $t_{p}$ to reach the Dirichlet stretched horizon. To understand the change in boundary condition as an effect of backreaction, here we discuss an initial set-up for a scattering type experiment. In particular, this transition will be argued to be time-dependent. This is explicitly realized from the overlap of wavefunction in two different backgrounds, which becomes time dependent. They are also related to the Bogoliubov coefficients defined as follows.

Since, we constructed the EXotic stretched horizon states from the same massive heavy field $\phi^{H}$ which backreacts the Dirichlet stretched horizon background by changing the probe normal modes $\omega_{s} \rightarrow \omega^{H}$, we have expansion of $\phi^{H}$ in terms of two complete yet independent set of wavefunctions satisfying K-G inner product as in the previous discussion. Let us rewrite them as follows:
\begin{align}
    \phi^{H}(r,t,\psi) = \sum_{\omega_{H},J'}\frac{1}{\sqrt{4\pi\omega_{H}}}\left[c_{\omega_{H},J'}f_{\omega_{H},J'}(r,t,\psi)+c_{\omega_{H},J'}^{\dagger}f^{*}_{\omega_{H},J'}(r,t,\psi)\right], 
\end{align}
 Here,
\begin{align}
   f_{\omega_{H},J'}(r,t,\psi) = \phi_{\omega_{H},J'}(r)e^{-i\omega_{H}t}e^{iJ'\psi};\; \; \omega_{H}=\omega_{s}\left(1+\frac{\log\nu}{\log\left(\frac{r_{h}}{2\epsilon}\right)}\right)\equiv\omega_{s}(1+\delta\omega).
\end{align}
We have only considered the first term in the perturbative expansion of $\delta\omega\equiv \frac{\log\nu}{\log\left(\frac{r_{h}}{2\epsilon}\right)}$, which is related to $\mathcal{O}(\frac{M}{M_{BTZ}})$ in the holographic `closed string' or gravity picture in single-sided BTZ.
On the other hand, we have also expanded the same heavy field in the basis with normal mode frequency $\omega_{s}$ satisfying EXotic stretched horizon boundary condition:
\begin{align}
    &\phi^{H}(r,t,\psi) = \sum_{\omega_{s},J}\frac{1}{\sqrt{4\pi\omega_{s}}}\left[\tilde{c}_{\omega_{s},J}\tilde{f}_{\omega_{s},J}(r,t,\psi)+\tilde{c}_{\omega_{s},J}^{\dagger}\tilde{f}^{*}_{\omega_{s},J}(r,t,\psi)\right]; \nonumber \\
   & \tilde{f}_{\omega_{s},J}(r,t,\psi) = \tilde{\phi}_{\omega_{s},J}(r)e^{-i\omega_{s}t}e^{iJ\psi}
\end{align}
Hence we can express $f_{\omega_{H},J'}$ in terms of linear combination of $\tilde{f}_{\omega_{s},J}$ and $\tilde{f}^{*}_{\omega_{s},J}$
\begin{align}
    f_{\omega_{H}}= \sum_{\omega_{s}}\left[\alpha_{\omega_{H},\omega_{s}}\tilde{f}_{\omega_{s}}+\beta_{\omega_{H},\omega_{s}}\tilde{f}^{*}_{\omega_{s}} \right]
\end{align}
From now we will omit the $J$ dependence. Hence by definition and orthonormalizability of K-G inner product, we have\cite{Crispino:2007eb}
\begin{align}
    \alpha_{\omega_{H},\omega_{s}} = (\tilde{f}_{\omega_{s}},f_{\omega_{H}})_{\text{K-G}}; \; \beta_{\omega_{H},\omega_{s}} =-(\tilde{f}^{*}_{\omega_{s}},f_{\omega_{H}})_{\text{K-G}}
\end{align}
Hence, to find the wave-function overlap, we should determine $\alpha$, $\beta$ at a constant $t$ slice. Following the appendix (A) of \cite{Burman:2023kko}, we find:
\begin{align}
    \alpha_{\omega_{H},\omega_{s}} &= \frac{(\omega_{s}+\omega_{H})e^{i(\omega_{s}-\omega_{H})t}}{4\pi\sqrt{\omega_{s}\omega_{H}}}\int d\psi e^{-i(J-J')\psi}\int dr \frac{r}{r^{2}-r_{h}^{2}}\tilde{\phi}_{\omega_{s}}^{*}(r)\phi_{\omega_{H}}(r) \nonumber \\
    &= \frac{1}{2}\left[\sqrt{\frac{\omega_{s}}{\omega_{H}}}+\sqrt{\frac{\omega_{H}}{\omega_{s}}} \;\right]e^{i(\omega_{s}-\omega_{H})t}\delta_{JJ'}\int dr \frac{r}{r^{2}-r_{h}^{2}}\tilde{\phi}_{\omega_{s}}^{*}(r)\phi_{\omega_{H}}(r)
\end{align}
Using $\omega_{H}=\omega_{s}(1+\delta\omega)$, we can expand 
\begin{align}\label{pert in phi}
    \phi_{\omega_{H}}(r) = \tilde{\phi}_{\omega_{s}}(r)+\delta\omega \frac{\partial\tilde{\phi}_{\omega_{s}}(r)}{\partial\omega}
\end{align}
Here, we used the fact that when $\omega_{H}=\omega_{s}$, $\phi=\tilde{\phi}$. From the orthonormality, we know
\begin{align}
    \int dr \frac{r}{r^{2}-r_{h}^{2}}\tilde{\phi}_{\omega_{s}}^{*}(r)\phi_{\omega_{s}}(r) = 1
\end{align}
Hence, using the perturbative expansion (\ref{pert in phi}), we get
\begin{align}
    \int \frac{r\;dr}{r^{2}-r_{h}^{2}}\tilde{\phi}_{\omega_{s}}^{*}(r)\phi_{\omega_{H}}(r) &= \int  \frac{r\; dr}{r^{2}-r_{h}^{2}}\tilde{\phi}_{\omega_{s}}^{*}(r)\phi_{\omega_{s}}(r)+\delta\omega\frac{\partial}{\partial\omega}\int\frac{r\; dr}{r^{2}-r_{h}^{2}}\tilde{\phi}_{\omega_{s}}^{*}(r)\phi_{\omega_{s}}(r)\nonumber \\
    &= 1
\end{align}
Hence finally we get
\begin{align}
    \alpha_{\omega_{H},\omega_{s}} = e^{-i\omega t\delta\omega}=e^{-i\omega\frac{\log\nu}{\log\left(\frac{r_{h}}{2\epsilon}\right)}t}
\end{align}
Similarly, one can show that
\begin{align}
    \beta_{\omega_{H},\omega_{s}} = -\frac{\log\nu}{2\log\left(\frac{r_{h}}{2\epsilon}\right)}e^{-i\omega t(2+\frac{\log\nu}{\log\left(\frac{r_{h}}{2\epsilon}\right)})} = -\frac{\delta\omega}{2}e^{-i\omega t(2+\delta\omega)}
\end{align}
One can also check that $|\alpha|^{2}-|\beta|^{2}=1$, since one need to neglect $(\delta\omega)^{2}$ term consistently by construction. Interestingly, this is reminiscent to wavefunction overlap computed in a single shockwave background between left and right of the shock in Kruskal coordinate\cite{Shenker:2014cwa}. However, the scrambling behavior is only visible in the Kruskal frame\footnote{This is true for single sided OTOC using scattering experiment. Alternatively, the deformed two-sided geodesic length also computes the same, provided one assume a \textit{smooth} geodesic length approximation for two point correlator connecting them in a shockwave background \cite{Giataganas:2026efu}.} as in \cite{Shenker:2014cwa}, where the Kruskal phase shift has exact $e^{\frac{2\pi}{\beta} t}$ dependence which can be understood from transforming the change in $r_{h}$ or $\delta\omega$ into Kruskal coordinate \cite{Shenker:2013pqa}. An interesting followup question would be, whether such effect could be captured from certain scattering experiment between the two states in this `open string' dual picture as well as by computing OTOC directly in the `open string' channel in $\epsilon \rightarrow 0$ limit by explicitly using modular quantization without exploiting the channel duality. To exploit the channel duality, one might also consider higher(six) point OTOC in the presence of heavy state $|h\rangle$ in the `closed string' channel. This might lead to a change in scrambling behavior after a parametrically large timescale. We expect this is to be consistent with the time scale of unitarity restoration as predicted from two point probe correlator in the finite $\epsilon$ stretched horizon background.

 \section{Dual of bcc primaries above BTZ threshold in modular quantization}\label{B}
In the `closed string' picture of modular quantization, obtained from the duality, the time is generated by $H_{\zeta}$, which is related to $\omega(=s+i\theta)$ by $\zeta=e^{i\Lambda\sqrt{d}\omega}$\cite{Das:2026npy}. Here, $\zeta$ is the frame of annulus, which in the shrinking limit($\epsilon \rightarrow 0$) could be thought of $S^{2}$ with two punctures at $\zeta=0,\infty$. In the shrinking limit, the primary Ishibashi state $|h\rangle\rangle$ becomes the conformal primary state $|h\rangle=\mathcal{O}_{h,h}(\zeta=0)|0\rangle$ as we observed in \cite{Das:2026npy}. We also explain that the geometric description of the state $|h\rangle$ can explicitly obtained from boundary graviton contribution reflected through Banados geometry in the holographic `closed string' channel. Here we review the geometric dual description as in \cite{Fitzpatrick:2015zha},\cite{Das:2024mlx}. 

To construct the state $|h\rangle$ using the boundary graviton contribution, one first need to find the boundary stress energy sourced by such state. Hence
\begin{align}\label{stress energy}
  -\frac{c}{12}L(\omega)\equiv  \langle h|T(\omega)|h\rangle &= \left(\frac{\partial\zeta}{\partial\omega}\right)^{2}\langle h|T(\zeta)|h\rangle+ \frac{c}{12}Sch\{\zeta,\omega\} \nonumber \\
    &= -h\Lambda^{2}d + \frac{c}{24}\Lambda^{2}d =\frac{c\Lambda^{2}d}{24}\left[1-\frac{24h}{c}\right] \nonumber \\
    &\equiv -\frac{c\Lambda^{2}d\alpha^{2}}{24}
\end{align}
Here we have defined $\alpha=\sqrt{1-\frac{24h}{c}}$. For $h>\frac{c}{24}$, we get the above (\ref{stress energy}). It is well-known that the general solution for vacuum Einstein equation in asymptotic AdS$_{3}$ is described by Banados geometry. In more details, one can find a set of large diffeomorphism $(z,\bar{z},u) \rightarrow (\omega,\bar{\omega},y)$ \cite{}, which map the reference Poincare AdS$_{3}$($\zeta,\bar{\zeta},u$) to a asymptotically AdS$_{3}$ metric in Fefferman-Graham(F-G) gauge $(\omega,\bar{\omega},y)$, which has the following form in Euclidean: 
\begin{align}\label{Banados}
    ds^{2}_{Ban} = \frac{dy^{2}+d\omega d\bar{\omega}}{y^{2}}+\frac{L(\omega)}{2}d\omega^{2}+\frac{\bar{L}(\bar{\omega})}{2}d\bar{\omega}^{2}+\frac{y^{2}L(\omega)\bar{L}(\bar{\omega})}{4}d\omega d\bar{\omega}
\end{align}
Here, $L(\omega),\bar{L}(\bar{\omega})$ capture the contribution to boundary stress tensor defined through a large diffeomorphism $\zeta=f(\omega)$. On the other hand, the reference Euclidean Poincare metric is
\begin{align}
    ds^{2}_{ref}=\frac{du^{2}+d\zeta d\bar{\zeta}}{u^{2}}
\end{align}
Hence to obtain the dual description of $|h\rangle$, (\ref{stress energy}) dictates that the boundary valued diffeomorphism is the following\footnote{In principle, one should use $\omega'$ in stead of $\omega$ for the following map to distinguish it from the former. However, here we are treating the map as the boundary valued diffeomorphism for constructing the state $|h\rangle$ with same $\omega$. This reflects the role-reversal of Euclidean space-time.}:
\begin{align}\label{map for h}
    \zeta=e^{-\Lambda\sqrt{d}\alpha\omega}
\end{align}
Hence substituting $L(\omega),\bar{L}(\bar{\omega})$ from (\ref{stress energy}) in (\ref{Banados}), we get
\begin{align}
    ds^{2}_{h} = \frac{dy^{2}+d\omega d\bar{\omega}}{y^{2}}+\frac{\Lambda^{2}d\alpha^{2}}{4}d\omega^{2}+\frac{\Lambda^{2}d\alpha^{2}}{4}d\bar{\omega}^{2}+\frac{y^{2}\Lambda^{4}d^{2}\alpha^{4}}{16}d\omega d\bar{\omega}
\end{align}
Using the substitution 
\begin{align}\label{radial map}
    r^{2}=\frac{(\Lambda^{2}d\alpha^{2}y^{2}-4)^{2}}{16y^{2}}, \; \omega=s+i\theta, \; \bar{\omega}=s-i\theta,
\end{align}
we finally obtain:
\begin{align}\label{conical def}
    ds^{2}_{h} = (r^{2}+\Lambda^{2}d\alpha^{2})ds^{2}+\frac{dr^{2}}{r^{2}+\Lambda^{2}d\alpha^{2}}+r^{2}d\theta^{2}
\end{align}
Here (\ref{map for h}) as well as the above Euclidean metric suggests the role reversal of Euclidean $(s,\theta)$ for modular quantization. Hence, there is a conical defect at $r=0$. The geometry will be the conical defect AdS$_{3}$ geometry once we analytically continue $s \rightarrow it$. We have further interpreted it in terms of new dynamical phase or non-heating phase, for which the conformal vacuum exhibit the same geometric dual interpretation as showed in \cite{Das:2024vqe}. 

We also notice that, by using the general form of large diffeomorphism \cite{Roberts:2012aq}, the explicit bulk mapping is the following:
\begin{align}
    \zeta = e^{-\Lambda\sqrt{d}\alpha\omega}\left[\frac{4-y^{2}\Lambda^{2}\alpha^{2}d}{4+y^{2}\Lambda^{2}\alpha^{2}d} \right]; \; \bar{\zeta} = e^{-\Lambda\sqrt{d}\alpha\bar{\omega}}\left[\frac{4-y^{2}\Lambda^{2}\alpha^{2}d}{4+y^{2}\Lambda^{2}\alpha^{2}d} \right]; \; u=\frac{4y\Lambda\sqrt{d}\alpha e^{2\Lambda\sqrt{d}\alpha s}}{4+y^{2}\Lambda^{2}\alpha^{2}d}
\end{align}
Here, by using the above map and (\ref{radial map}), we can explicitly see that $r=0$ is getting mapped to fixed points of modular quantization $\zeta=\bar{\zeta}=0$ :
\begin{align}
    (r=0) \implies (\Lambda^{2}d\alpha^{2}y^{2}=4) \implies (\zeta=\bar{\zeta}=0)
\end{align}
Hence one of the fixed-point cut-offs is further mapped to $r=\epsilon$. We have used this fact as a \textit{stagnation point cut-off in time}, while reinterpreted the geometry in dS by $l_{AdS}\rightarrow il_{dS}$ in the main text. On the other hand, the other fixed point has been reinterpreted to AdS-Rindler (stretched) horizon as $\zeta=\infty$ maps to analytically continued exterior horizon. That was also understood in terms of EXotic stretched horizon in this note.

\end{document}